\documentclass[aps,reprint,superscriptaddress,amsmath,amssymb]{revtex4-2}

\usepackage{graphicx}
\usepackage{color}
\usepackage{booktabs}
\usepackage{hyperref}

\newcommand{\C}[1]{\multicolumn{1}{c}{#1}}

\usepackage{siunitx}
\begin{document}

% Use the \preprint command to place your local institutional report
% number in the upper righthand corner of the title page in preprint mode.
% Multiple \preprint commands are allowed.
% Use the 'preprintnumbers' class option to override journal defaults
% to display numbers if necessary
%\preprint{}

%Title of paper
\title{
 Real-time adaptive nonlinear feedforward in a measurement-based optical quantum computing platform
}

% repeat the \author .. \affiliation  etc. as needed
% \email, \thanks, \homepage, \altaffiliation all apply to the current
% author. Explanatory text should go in the []'s, actual e-mail
% address or url should go in the {}'s for \email and \homepage.
% Please use the appropriate macro foreach each type of information

% \affiliation command applies to all authors since the last
% \affiliation command. The \affiliation command should follow the
% other information
% \affiliation can be followed by \email, \homepage, \thanks as well.

\author{Atsushi Sakaguchi}
\thanks{These authors contributed equally to this work.}
\affiliation{RIKEN Center for Quantum Computing, 2-1 Hirosawa, Wako, Saitama 351-0198, Japan.}

\author{Shota Yokoyama}
\thanks{These authors contributed equally to this work.}
\affiliation{RIKEN Center for Quantum Computing, 2-1 Hirosawa, Wako, Saitama 351-0198, Japan.}

\author{Warit Asavanant}
\affiliation{RIKEN Center for Quantum Computing, 2-1 Hirosawa, Wako, Saitama 351-0198, Japan.}
\affiliation{Department of Applied Physics, School of Engineering, The University of Tokyo, 7-3-1 Hongo, Bunkyo-ku, Tokyo 113-8656, Japan.}
\affiliation{OptQC Corp., 3-28-13 Nishi-Ikebukuro, Toshima-ku, Tokyo 171-0021, Japan.}

\author{Kan Takase}
\affiliation{RIKEN Center for Quantum Computing, 2-1 Hirosawa, Wako, Saitama 351-0198, Japan.}
\affiliation{Department of Applied Physics, School of Engineering, The University of Tokyo, 7-3-1 Hongo, Bunkyo-ku, Tokyo 113-8656, Japan.}
\affiliation{OptQC Corp., 3-28-13 Nishi-Ikebukuro, Toshima-ku, Tokyo 171-0021, Japan.}

\author{Hironari Nagayoshi}
\affiliation{Department of Applied Physics, School of Engineering, The University of Tokyo, 7-3-1 Hongo, Bunkyo-ku, Tokyo 113-8656, Japan.}

\author{Jun-ichi Yoshikawa}
\affiliation{RIKEN Center for Quantum Computing, 2-1 Hirosawa, Wako, Saitama 351-0198, Japan.}

\author{Takuji Hiraoka}
\affiliation{OptQC Corp., 3-28-13 Nishi-Ikebukuro, Toshima-ku, Tokyo 171-0021, Japan.}
\affiliation{Fixstars Amplify Corporation, 1-1-1 Shibaura, Minato-ku, Tokyo 105-0023, Japan.}

\author{Akira Furusawa}
\email[Contact author: ]{akiraf@ap.t.u-tokyo.ac.jp} 
\affiliation{RIKEN Center for Quantum Computing, 2-1 Hirosawa, Wako, Saitama 351-0198, Japan.}
\affiliation{Department of Applied Physics, School of Engineering, The University of Tokyo, 7-3-1 Hongo, Bunkyo-ku, Tokyo 113-8656, Japan.}

\author{Hidehiro Yonezawa}
\email[Contact author: ]{hidehiro.yonezawa@riken.jp} 
\affiliation{RIKEN Center for Quantum Computing, 2-1 Hirosawa, Wako, Saitama 351-0198, Japan.}

\begin{abstract}

Nonlinear feedforward is a key capability for implementing non-Gaussian operations in continuous-variable quantum information processing. In this work, we integrate nonlinear feedforward into a time-multiplexed measurement-based optical quantum computing platform, introducing non-Gaussian features into the system. Although the absence of non-Gaussian ancillae confines the operations to the classical non-Gaussian regime, this integration significantly expands the functional versatility of our optical quantum computing architecture. As a proof of concept, we implement the cubic phase gate circuit, an essential building block for universal continuous-variable quantum computing, and investigate its performance across various gate parameters and input amplitudes. Furthermore, as a demonstration of concatenated cubic phase gate circuits, we implement a circuit for a single step of a decomposed nonlinear unitary operation designed for binary coherent state discrimination. These results mark an important milestone toward universal continuous-variable quantum computing and establish a foundational framework for future applications. 
	
\end{abstract}

% insert suggested keywords - APS authors don't need to do this
%\keywords{}

%\maketitle must follow title, authors, abstract, and keywords
\maketitle

% body of paper here - Use proper section commands
% References should be done using the \cite, \ref, and \label commands
\section{Introduction}

Continuous-variable (CV) quantum computation~\cite{braunstein2005quantum,asavanant2022optical,takeda2019toward} is an alternative quantum computing approach to conventional qubit quantum computation. It is based on two conjugate quadrature operators $\hat{x}$ and  $\hat{p}$ with the commutation relation $\left[\hat{x}, \hat{p} \right]=i$ (where we set  the reduced Planck constant $\hbar=1$). The efficient generation and measurement of resource squeezed states and scalability with optical multiplexing techniques make it a good candidate for a practical quantum computer. A large-scale Gaussian processing platform that performs a linear transformation of the quadrature operators has been demonstrated  with a cloud-based system~\cite{yokoyama2025afullstack} and an open-source software development kit~\cite{mqc3SDK}.    

While preliminary applications with a Gaussian quantum computing platform have been investigated~\cite{yokoyama2026CVQAOA}, this platform is not universal and is limited to a classically simulatable regime. It is well known that non-Gaussian operations, i.e., nonlinear transformations of the quadrature operators, are required to unlock the full potential of CV quantum computing~\cite{lloyd1999quantum}. Since the direct implementation of a non-Gaussian operation is often difficult, a standard way to implement it is measurement-based realization with a non-Gaussian ancilla state that is prepared offline~\cite{gottesman2001encoding}. This is where nonlinear feedforward (NLFF) comes into play. 

\begin{figure*}
	\centering
	\includegraphics[scale=1]{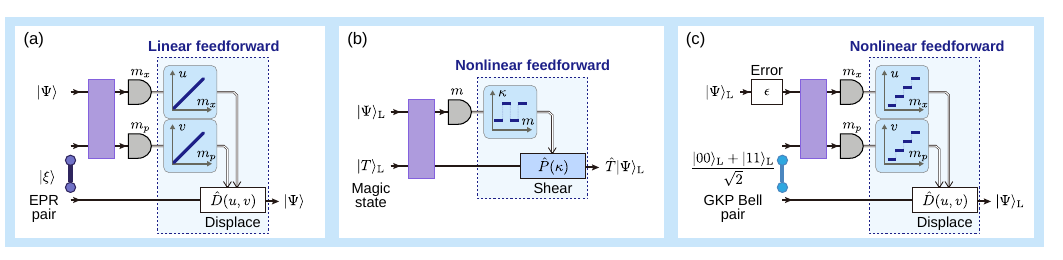}
	\caption{Feedforward in quantum operations. Boxes with two inputs and two outputs represent two-mode gates. The measurements represent homodyne detection of the quadrature operators. (a) Quantum teleportation with linear feedforward. (b) Gate teleportation with a magic state and nonlinear feedforward. The subscript $\text{L}$ denotes a GKP logical qubit. (c) Teleportation-based GKP error correction with nonlinear feedforward.}
	\label{fig1}
\end{figure*}

Figure~\ref{fig1} shows example implementations of quantum operations with measurement and feedforward, including both linear and nonlinear feedforward. Here, feedforward consists of signal processing of the measurement outcomes followed by a controlled quantum operation. We use the term ``linear feedforward'' for linear signal processing to control displacement operations, and ``nonlinear feedforward'' for nonlinear signal processing to control Gaussian operations. Figure~\ref{fig1}(a) shows conventional quantum teleportation with linear feedforward, where $x$ and $p$ quadratures are measured by homodyne detectors, followed by linear signal processing to control displacement operations. Figures~\ref{fig1}(b) and \ref{fig1}(c) show non-Gaussian operations using non-Gaussian states combined with tailored nonlinear feedforward. Figure~\ref{fig1}(b) shows gate teleportation with a magic state, where the measurement outcome is binarized to control a shear operation, while Fig.~\ref{fig1}(c) shows  Gottesman-Kitaev-Preskill (GKP) error correction with a GKP Bell state, where the measurement outcomes are binned to control displacement operations~\cite{gottesman2001encoding}. 

Furthermore, various types of NLFF are used for different settings, such as modulo-based feedforward in Steane-type GKP error correction~\cite{gottesman2001encoding}, polynomial and inverse-trigonometric feedforward in nonlinear quadrature phase gates~\cite{marek2018general}, and more general nonlinear functions in multimode higher-order non-Gaussian gates~\cite{hanamura2024implementing}. In addition, in measurement-based quantum computing architectures, Gaussian operations such as shear,  controlled-$Z$, and beam splitter operations can be controlled via the measurement bases, whose angles generally depend nonlinearly on the operation parameters, and thus nonlinear signal processing (i.e., NLFF) is inherently required to adaptively control these parameters.

It is also worth noting that NLFF is the origin of non-Gaussian transformations in measurement-based realizations. Thus, stronger and higher-order nonlinear transformations can be realized with tailored NLFF, whereas non-Gaussian ancilla states are required to suppress unwanted noise and achieve quantum non-Gaussian operations~\cite{miyata2016implementation}.   

NLFF was demonstrated with an approximate cubic phase state ancilla (a superposition of vacuum and single-photon states) to implement cubic phase gate measurements in Ref.~\cite{sakaguchi2023nonlinear}. The main difficulty lies in fast data processing in a field-programmable gate array (FPGA) and the synchronization of FPGA latency with an optical delay. The implementation in Ref.~\cite{sakaguchi2023nonlinear} is limited to a stand-alone system for a single input mode. Incorporating NLFF into a scalable optical system remains a challenge.

In this paper, we demonstrate nonlinear feedforward on a time-multiplexed measurement-based optical quantum computing platform, which uses a quad-rail lattice (QRL) cluster state with 101 input modes at a clock frequency of 100~MHz. Although our system works without the non-Gaussian ancilla states required for genuine quantum non-Gaussian operations, the NLFF functionality significantly expands its computational capability. Our system is capable of applying arbitrary functions to the measurement results and using them to control subsequent Gaussian operations at chosen time slots.
We implement a circuit for a cubic phase gate (CPG) in the QRL architecture as a primary example utilizing NLFF. Furthermore, as an example of a multiple-CPG circuit, we construct a circuit corresponding to a single step of a decomposed  nonlinear unitary operation for binary coherent state discrimination.  

The paper is organized as follows. In Sec.~\ref{sec:system}, we describe our system, focusing on the implementation of real-time nonlinear feedforward. In Sec.~\ref{sec:CPG}, we present the implementation of the CPG circuit within the QRL architecture, and in Sec.~\ref{sec:multipleCPG}, we present an application circuit utilizing  multiple CPGs. Finally, Sec.~\ref{sec:conclusion} provides a discussion and concludes the paper.

\section{System}
\label{sec:system}

\subsection{Measurement-based computation with a quad-rail lattice cluster state incorporating nonlinear feedforward}

\begin{figure*}
	\centering
	\includegraphics[width=\textwidth]{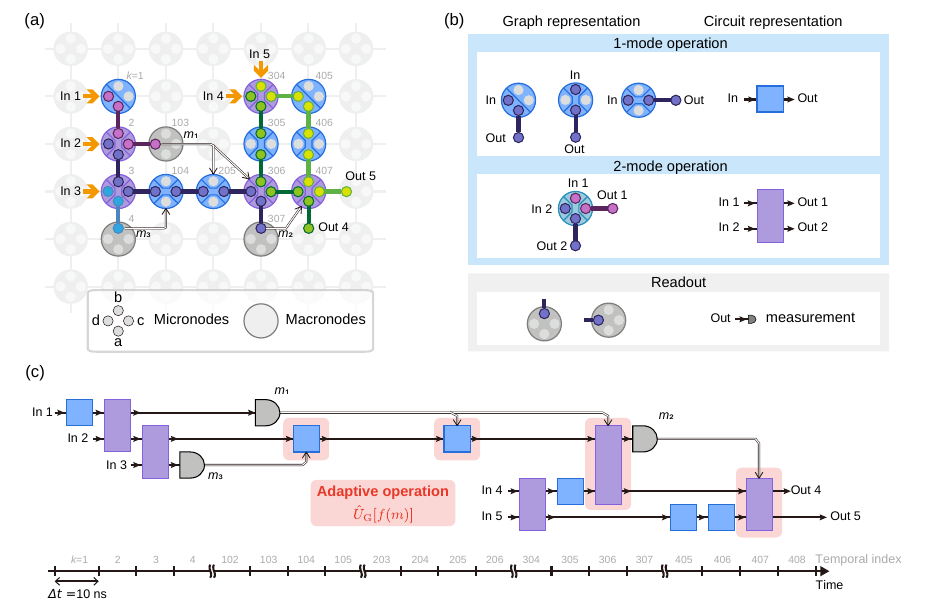}
	\caption{Nonlinear feedforward in quad-rail lattice cluster state architecture. (a) Graph representation of computation and nonlinear feedforward. (b) Operations at an individual macronode represented by a graph and a circuit. (c) Operations represented in time sequence.  }
	\label{fig2}
\end{figure*}

Figure~\ref{fig2} shows the implementation of NLFF in a time-multiplexed QRL architecture. As shown in the graph representation of Fig.~\ref{fig2}(a) (with the corresponding circuit representations in Fig.~\ref{fig2}(b)), each quantum mode is represented by a circle, referred to as a micronode, and four of them (a, b, c, and d) are grouped as a macronode existing in the same time slot $k$. In this graph, the time sequence progresses from top to bottom, and then from left to right, where a macronode to the right corresponds to one delayed by $N=101$ time slots. 
While the graph is depicted as a two-dimensional lattice, its actual topology is cylindrical without boundaries.
The connections between micronodes indicate bipartite entanglement, forming the approximate Einstein-Podolsky-Rosen (EPR) state. A two-input-two-output quantum Gaussian operation is executed through sequential measurements of the macronode followed by feedforward. 

\begin{table*}[htbp]
	\centering
	\caption{Examples of Gaussian operations implementable using a single macronode on the QRL. The beam splitter $\hat{B}(r,\theta)$ realized here is not the standard form $\hat{B}(r)$, but includes additional local phase rotations. Wiring corresponds to the teleportation operation, and $\hat{I}_2$ is the single-mode identity operator. The measurement bases listed here correspond to crossed operations. For the twisted operations, the measurement bases $\theta^\text{A}$ and $\theta^\text{B}$ are interchanged. Detailed information including other operations can be found in Ref.~\cite{yokoyama2025afullstack}.}
	\label{Tab:GaussianGates}
	\begin{tabular}{lccc}	
		\toprule
		\textbf{Name} & \textbf{Operator} & \textbf{Matrix Representation} & \textbf{Measurement Bases} $(\theta^\text{A},\theta^\text{B},\theta^\text{C},\theta^\text{D})$\\
		\midrule
		
		Displacement & $\hat{D}(d_x,d_p) = e^{i (d_p\hat{x} - d_x\hat{p} )}$ & --- & --- \\
		\addlinespace

		Rotation 
		& 
		$\hat{R}(\psi)= e^{i \tfrac{\psi}{2} (\hat{x}^2 +\hat{p}^2 )}$ 
		& 
		$\boldsymbol{R}(\psi)
		=\begin{pmatrix} \cos \psi & -\sin \psi \\ \sin \psi & \cos \psi 
		\end{pmatrix}$
		& 
		$\left(
		\frac{\psi}{2},\frac{\psi}{2} + \frac{\pi}{2}, \frac{\psi}{2}, \frac{\psi}{2} + \frac{\pi}{2}
		\right)$
		\\
		\addlinespace
		
		Wiring  
		& 
		$\hat{I}_2$ 
		& 
		$\boldsymbol{I}_2
		=\begin{pmatrix} 1 & 0 \\ 0 & 1 
		\end{pmatrix}$
		& 
		$\left(
		0,\frac{\pi}{2}, 0, \frac{\pi}{2} 
		\right)$
		\\
		\addlinespace

		X-invariant shear & $\hat{P}(\kappa) = e^{i \kappa \hat{x}^2 }$ & 
		$\boldsymbol{P}(\kappa) 
		=\begin{pmatrix} 1 & 0 \\2\kappa & 1 \end{pmatrix}$ 
		& $\left(
		\arctan\kappa, \frac{\pi}{2}, \arctan\kappa, \frac{\pi}{2}
		\right)$
		\\
		\addlinespace

		Controlled-$Z$  & $\hat{C}_Z(g) = e^{i g \hat{x}_1\hat{x}_2}$ & 
		$\boldsymbol{C}_Z(g) =
		\begin{pmatrix} 1 & 0 & 0 & 0 \\ 0 & 1 & g & 0 \\ 0 & 0 & 1 & 0  \\ g & 0 & 0 & 1  \end{pmatrix}$
		& $\left(
				\arctan\left(-\frac{g}{2}\right), \frac{\pi}{2}, \arctan\left(\frac{g}{2}\right), \frac{\pi}{2}
		\right)$
		\\
		\addlinespace

		Beam splitter 
		& 
		$\hat{B}(r,\theta)= \hat{R}_1(\theta)\hat{R}_2(\theta) \hat{R}_2(-\tfrac{\pi}{2})$
 		&
 		$\boldsymbol{B}(r,\theta)	=
 		\left[
 		\boldsymbol{I}_2 \otimes \boldsymbol{R}(\theta)
 		\right]
 		\begin{pmatrix} \boldsymbol{I}_2  & 0   \\ 0 & \boldsymbol{R}(-\frac{\pi}{2}) \end{pmatrix}$
 		&
		$\left(
			\frac{\theta+\psi}{2}, \frac{\theta+\psi + \pi}{2}, 
			\frac{\theta-\psi}{2}, \frac{\theta-\psi + \pi}{2}
		\right)$ 
		\\ [8pt]
		&
		\quad 
		$\times \hat{B}(r)\hat{R}_2(\tfrac{\pi}{2})$ 
		&
		\qquad \quad  
		$\times
		\left[
		\boldsymbol{B}_2(r) \otimes \boldsymbol{I}_2
		\right]
		\begin{pmatrix} \boldsymbol{I}_2  & 0   \\ 0 & \boldsymbol{R}(\tfrac{\pi}{2}) \end{pmatrix}$ 
		&
		with $\psi =\arccos r$
		\\ [8pt]
		&
%		\qquad 
		where
		$\hat{B}(r) = e^{-i \psi (\hat{x}_1\hat{p}_2 - \hat{p}_1 \hat{x}_2 )}$ 
		&
		\quad \quad 
		 $\boldsymbol{B}_2(r) = 
		\begin{pmatrix} r & -\sqrt{1-r^2}   \\ \sqrt{1-r^2} & r \end{pmatrix}$
		&
		\\ [8pt]
		\bottomrule
	\end{tabular}
\end{table*}

In Fig.~\ref{fig2}(a), we emphasize the ``adaptive feedforward'' operations based on the readout results $m_1$, $m_2$, and $m_3$, which are connected to subsequent macronodes via double lines. Here, we use the term ``adaptive feedforward,'' including linear and nonlinear feedforward, to distinguish it from ``intrinsic feedforward,'' which refers to linear feedforward applied to the neighboring macronodes (from time slot $k$ to $k+1$ and $k+N$) via bipartite entanglement whenever a Gaussian operation is executed on a macronode. For simplicity, intrinsic feedforward is omitted from Fig.~\ref{fig2}(a) (for details, see Ref.~\cite{yokoyama2025afullstack}). In contrast to intrinsic feedforward, which is inherent to every Gaussian operation, adaptive feedforward is selectively applied to feed readout outcomes into subsequent operations at chosen time slots, enabling conditional control of Gaussian operations.
The time sequence with adaptive feedforward is expressed in Fig.~\ref{fig2}(c). While adaptive feedforward requires additional time for processing and is thus applied only to a mode after a certain period of time, we can select arbitrary functions to control Gaussian operations on chosen modes. This flexibility of adaptive feedforward makes the platform capable of implementing complex circuits incorporating multiple non-Gaussian operations.

Before explaining operations with adaptive feedforward, we describe standard Gaussian operations in our system, which are implementable on an individual macronode utilizing intrinsic feedforward.
Examples of Gaussian operations  are listed in Table~\ref{Tab:GaussianGates}, along with their operators, the corresponding matrices, and the measurement bases  $\left( \theta^\text{A}, \theta^\text{B}, \theta^\text{C}, \theta^\text{D}\right)$ required for those operations. Here, the measurement basis indices are A, B, C, and D because the measured modes are different from the computational modes a, b, c, and d as explained later. The basic operation is a two-mode operation whose inputs are micronodes b and d at macronode $k$, and the outputs are micronode b at macronode $k+1$ and micronode d at macronode $k+N$ as
\begin{align}
	\label{eq:QRL_operation}
	\begin{pmatrix} \hat{x}^\text{b}_{k+1} \\ \hat{p}^\text{b}_{k+1} \\
					\hat{x}^\text{d}_{k+N} \\ \hat{p}^\text{d}_{k+N}
	\end{pmatrix} 
	&= \boldsymbol{S}_k
		\begin{pmatrix} \hat{x}^\text{b}_{k} \\ \hat{p}^\text{b}_{k} \\ 
						\hat{x}^\text{d}_{k} \\ \hat{p}^\text{d}_{k}
		\end{pmatrix}
	+	\boldsymbol{d}_{k+1,k+N}^\text{pre} + \boldsymbol{\hat{\Delta}}_k
	, \\
	\boldsymbol{S}_k &=
		\begin{pmatrix} S_{11} & S_{12} & S_{13} & S_{14} \\
						S_{21} & S_{22} & S_{23} & S_{24} \\
						S_{31} & S_{32} & S_{33} & S_{34} \\
						S_{41} & S_{42} & S_{43} & S_{44} 
	\end{pmatrix}
	,
\end{align}
where $\boldsymbol{S}_k$ is a symplectic matrix representing a linear transformation, 
$\boldsymbol{d}_{i,j}^\text{pre} = 	\left( 
									\text{x}^\text{b}_{i}, 
									\text{p}^\text{b}_{i},
									\text{x}^\text{d}_{j},
									\text{p}^\text{d}_{j}
								\right)^\text{T}$ 
is the preset arbitrary displacement, and 
$\boldsymbol{\hat{\Delta}}_k 
 = \sqrt{2}\boldsymbol{\hat{\delta}}_k
 = \sqrt{2}\left( \hat{\delta}_k^\text{B}, 
 				  \hat{\delta}_k^\text{A},
 				  \hat{\delta}_k^\text{D}, 
 				  \hat{\delta}_k^\text{C}
 			\right)^\text{T}$ 
is an additional noise term due to nonzero nullifier $\boldsymbol{\hat{\delta}}_k$.
A single-mode operation is implemented by setting the same operations onto the two input modes separately as $\boldsymbol{S} = \begin{pmatrix} \boldsymbol{U}_2 & 0  \\ 0 &\boldsymbol{U}_2\end{pmatrix}$, where $\boldsymbol{U}_2$ is a $2 \times 2$ matrix representing single-mode operations.

The output modes $(\text{b}, k+1)$ and $(\text{d}, k+N)$ can be exchanged by swapping the measurement bases $\theta^\text{A}_k$ and $\theta^\text{B}_k$. We refer to this swapped operation as a twisted operation, while the original operation is called a crossed operation. 
 Full descriptions of these operations can be found in  Ref.~\cite{yokoyama2025afullstack}. 

By using adaptive feedforward, our system is capable of controlling these Gaussian operations using preceding measurement outcomes. Based on the readout results $m_{k-l}^{i}$ and $m_{k-l'}^{i'}$ ($i,i' =$ b or d), the Gaussian operation at time $k$ can be executed as
\begin{align}
	\begin{pmatrix} \hat{x}^\text{b}_{k+1} \\ \hat{p}^\text{b}_{k+1} \\
		\hat{x}^\text{d}_{k+N} \\ \hat{p}^\text{d}_{k+N}
	\end{pmatrix} 
	&= \boldsymbol{S}_k\left[ f(m_{k-l}^i)\right]
	\begin{pmatrix} \hat{x}^\text{b}_{k} \\ \hat{p}^\text{b}_{k} \\ 
		\hat{x}^\text{d}_{k} \\ \hat{p}^\text{d}_{k}
	\end{pmatrix}
	+	\boldsymbol{d}_{k+1,k+N}^\text{pre}
	\notag \\
	&+	\boldsymbol{d}_{k+1,k+N}^\text{ad}\left[f_\text{dis}(m_{k-l'}^{i'})\right]
	+\boldsymbol{\hat{\Delta}}_k,
\end{align}
where $f(\cdot)$ and $f_\text{dis}(\cdot)$ are arbitrary functions determining the parameters of the Gaussian operation (excluding displacement) and the displacement, respectively. This extended capability enables non-Gaussian operations in the QRL architecture. We discuss the experimental implementation, its capabilities, and limitations in the following subsection.

\subsection{Experimental setup}

\begin{figure*}[t]
	\centering
	\includegraphics[width=\textwidth]{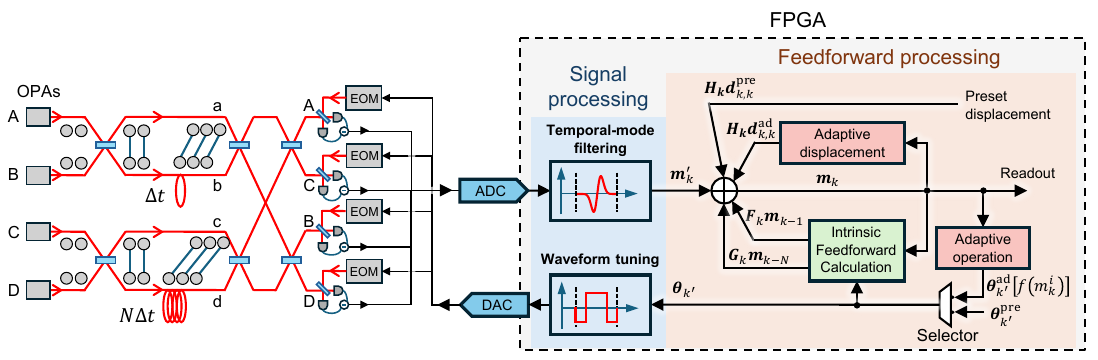}
	\caption{Experimental setup focusing on the FPGA configuration. Based on a user-defined quantum circuit, a local server provides the FPGA with the preset displacements, preset measurement bases, and settings for adaptive displacements and operations. The selector chooses preset or adaptively set measurement bases according to the quantum circuit configuration. OPA: optical parametric amplifier; EOM: electro-optic modulator; ADC: analog-to-digital converter; DAC: digital-to-analog converter; FPGA: field-programmable gate array.}
	\label{fig3}
\end{figure*}

The actual system is shown in Fig.~\ref{fig3}. The optical setup is the same as in Ref.~\cite{yokoyama2025afullstack}. A continuous-wave fiber laser at 1545.32~nm is used as a laser source. Four optical parametric amplifiers (OPAs) are used as squeezed light sources. The clock frequency is set to 100~MHz, and the duration of each wavepacket is set to 10~ns. The optical delay lines are set to 10~ns and 101$\times$10~ns ($N=101$), respectively. The modes right after the delay lines are the computational modes (or micronodes) labeled as a, b, c, and d. The computational modes are processed by four 50:50 beam splitters (or a four-splitter), and then measured by four homodyne detectors (A, B, C, and D). The homodyne outputs are recorded by an FPGA. The measurement bases of those homodyne measurements $\left( \theta^\text{A}, \theta^\text{B}, \theta^\text{C}, \theta^\text{D}\right)$ are also controlled by the FPGA. The squeezing (or nullifier) variances of this system are around $-4.5$~dB, while the anti-squeezing variances are around 9~dB. 

Compared to the previous experiment~\cite{yokoyama2025afullstack}, in this work, the FPGA has been fully updated. In the previous system, the FPGA simply collected measurement data and applied the preset voltages to  electro-optic modulators (EOMs) to control the measurement bases. The feedforward operations were executed in postprocessing. The updated system, however, implements the feedforward operations inside the FPGA in real time. This enables adaptive feedforward with an arbitrary function applied to the measured results. 

As shown on the right side of Fig.~\ref{fig3}, the homodyne outputs are first recorded by an analog-to-digital converter (ADC) and then subjected to temporal-mode filtering \cite{yokoyama2025afullstack} to obtain the results at time slot $k$, $\boldsymbol{m}_k'$. Feedforward operations are then applied to these results to complete the quantum operation at time slot $k$ as
\begin{align}
	\boldsymbol{m}_k &= \boldsymbol{m}_k' 
						+ \boldsymbol{F}_k \boldsymbol{m}_{k-1} 
						+ \boldsymbol{G}_k \boldsymbol{m}_{k-N} 
						\notag \\
						& \quad + \boldsymbol{H}_k \left( 
								\boldsymbol{d}_{k,k}^\text{pre} + \boldsymbol{d}_{k,k}^\text{ad}[f_\text{dis}(m_{k-l'}^{i'})]
											\right),
\label{eq:FF_mk}
\end{align}  
where the matrices $\boldsymbol{F}_{k}(\boldsymbol{\theta}_k,\boldsymbol{\theta}_{k-1})$ and $\boldsymbol{G}_{k}(\boldsymbol{\theta}_k,\boldsymbol{\theta}_{k-N})$ correspond to the feedforward coefficient matrices from $k-1$ to $k$ and from $k-N$ to $k$, respectively, and $\boldsymbol{H}_k(\boldsymbol{\theta}_k)$ is the coefficient matrix for the  displacements. The explicit expressions for these matrices can be found in Appendix~\ref{App:FFcoefs} as well as in Ref.~\cite{yokoyama2025afullstack}. 

When a Gaussian operation at time slot $k'$ is controlled by a function of the readout result of mode $i$~($=$ b or d) at time slot $k$,  $f(m_{k}^i)$, the measurement bases at time slot $k'$, $\boldsymbol{\theta}_{k'}^\text{ad}$, are calculated to achieve the designated operation with the parameter determined by $f(m_{k}^i)$. 
For example, if the parameter $\kappa$ of the shear operation at time slot $k'$ is determined as 
$\kappa = f(m_{k}^\text{b})$, which is a function of the readout result of mode b at time slot $k$,  
the measurement bases at time slot $k'$ are set to $\boldsymbol{\theta}_{k'}^\text{ad} = 
\left(
	  \arctan[f(m_{k}^\text{b})] 
	, \frac{\pi}{2} 
	, \arctan[f(m_{k}^\text{b})] 
	, \frac{\pi}{2} 
\right)$ 
(see Table~\ref{Tab:GaussianGates}).
If a Gaussian operation at time slot $k'$ is a standard preset operation, the measurement bases are given by $\boldsymbol{\theta}_{k'}^\text{pre}$.  

The measurement bases $\boldsymbol{\theta}_{k'}$ are then subjected to waveform tuning~\cite{yokoyama2025afullstack} and output via a digital-to-analog converter (DAC). The output signals are amplified and then applied to the EOMs. This waveform tuning is performed to ensure that the average voltage applied to each EOM is kept at zero.

NLFF in this system is designed to execute arbitrary functions on the readout results, making it possible to implement various NLFF schemes required for tasks such as GKP qubit operations~\cite{gottesman2001encoding} and non-Gaussian gates~\cite{marek2018general,hanamura2024implementing}. In the next section, we present an implementation of a CPG circuit. Furthermore, integration into the QRL architecture gives our system strong scalability, enabling straightforward realization of circuits with multiple NLFF operations. This strength is examined with  a two-CPG circuit in Sec.~\ref{sec:multipleCPG}. 

Lastly, we note the practical constraints of our current feedforward system. 
Adaptive operations cannot be executed instantaneously due to the required processing time. Furthermore, there is also an upper limit on applying adaptive operations to distant time slots due to finite memory. In our current system, adaptive displacement can be applied 5 to 255 time slots after the readout. This operation is processed relatively quickly because the processing loop is closed within the FPGA. On the other hand, adaptive measurement basis control incurs additional latency because the loop involves the ADC, DAC, and EOMs, as well as optical paths. As a result, adaptive basis control can be applied 56 to 310 time slots after the readout. Additionally, the current system is only capable of handling one readout per adaptive operation parameter. Future developments will expand these capabilities.

\section{Cubic phase gate circuit using nonlinear feedforward in quad-rail lattice architecture}
\label{sec:CPG}

\begin{figure*}
	\centering
	\includegraphics[scale=1.0]{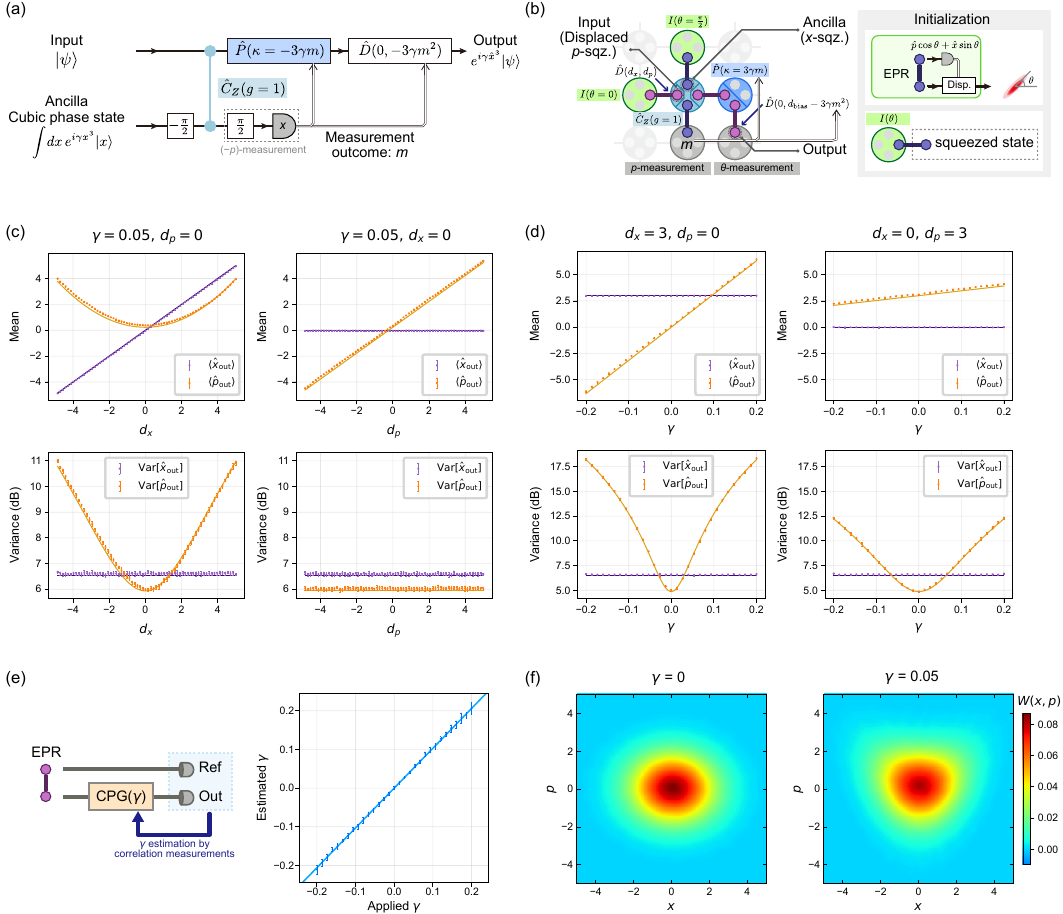}
	\caption{Cubic phase gate circuit with nonlinear feedforward. 
		(a) Original proposal using a cubic phase state ancilla and nonlinear feedforward. 
		(b) Implementation of the CPG circuit on the QRL. Here, the ancilla state is an $x$-squeezed state instead of the cubic phase state due to constraints of the current system, confining the operation to the classical non-Gaussian regime.
		(c) Measured outputs as functions of input displacements for a fixed gate parameter $\gamma=0.05$. 
		(d) Measured outputs as a function of the gate parameter $\gamma$ for fixed input displacements. In (c) and (d), the solid lines are theoretical predictions, taking into account finite nullifier variances. 
		(e) Estimation of the experimental parameter $\gamma$ using EPR states. Estimated $\gamma$ vs. applied $\gamma$ with a linear fit.
		(f) State tomography of the experimental output states for $\gamma = 0$ (left) and $\gamma = 0.05$ (right) with $d_x=d_p=0$.}
	\label{fig4}
\end{figure*}

In this section, we implement the circuit for the CPG, $e^{i\gamma \hat{x}^3}$, to verify the functionality of NLFF in the QRL architecture. The CPG is the most fundamental non-Gaussian gate, which forms a universal gate set along with Gaussian gates, and requires both NLFF and a non-Gaussian ancilla state. 
Although the implemented operation here does not achieve genuine quantum non-Gaussianity due to the lack of a non-Gaussian ancilla state, it operates in the classical non-Gaussian regime and exhibits non-Gaussian characteristics arising from NLFF.  While we focus on the CPG circuit here as a primary example, other  basic operations utilizing real-time adaptive feedforward, including quantum teleportation and squeezing, are presented in Appendices~\ref{App:Teleportation} and~\ref{App:Squeezing}. In addition, an example using nonlinear feedforward with modulo functions is given in Appendix~\ref{App:ErrorCorrection}. 
 
Figure~\ref{fig4}(a) shows a circuit diagram to implement an ideal CPG using a cubic phase state (CPS) ancilla $\int dx e^{i\gamma x^3} \left| x \right\rangle$, a $\hat C_Z$ gate, an $x$-measurement, and nonlinear feedforward~\cite{gottesman2001encoding}. Additional rotation operations are introduced to compensate for the use of the $\hat C_Z$ gate instead of the inverse SUM gate in the original proposal. The measurement outcome $m$ is processed and used to control the shear operation $\hat{P}(\kappa = -3 \gamma m)$ and the displacement $\hat{D}(0,-3\gamma m^2)$ on the remaining mode. In the ideal case, the input mode quadratures $\hat{x}_\text{in}$ and $\hat{p}_\text{in}$ are transformed as
\begin{align}
	\hat{x}_\text{out} &= \hat{x}_\text{in}, \\
	\hat{p}_\text{out} &= \hat{p}_\text{in} + 3 \gamma \hat{x}_\text{in}^2.
\end{align}
While the $x$ quadrature remains unchanged, the $p$ quadrature acquires a term quadratic in the $x$ quadrature. If the ancilla state is not ideal, the output $p$ quadrature receives an additional noise term, $\hat{p}_\text{anc} - 3 \gamma \hat{x}_\text{anc}^2$, whose eigenstate corresponds to the ideal CPS.

Figure~\ref{fig4}(b) shows an implementation of the CPG circuit in our QRL architecture. The rotation operations in Fig.~\ref{fig4}(a) are absorbed into the ancilla state and the measurement, respectively. As a result, in this implementation, we measure the $p$ quadrature instead of the $x$ quadrature, and the ancilla state becomes an eigenstate of $\hat{x}_\text{anc} - 3 \gamma \hat{p}_\text{anc}^2$ instead of $\hat{p}_\text{anc} - 3 \gamma \hat{x}_\text{anc}^2$ in the ideal limit.

Since the current system does not have a non-Gaussian ancilla state, both the ancilla and input states are prepared through the initialization process~\cite{yokoyama2025afullstack}. The initialization provides a displaced squeezed thermal state with an arbitrary angle. Here, the input is prepared as a $p$-squeezed state with an embedded displacement $(d_x,d_p)$, while the ancilla state is prepared as an $x$-squeezed state. 
Since the ancilla state is nonideal and each step of the process introduces additional noise, the output contains additional noise terms (see Appendix~\ref{App:CPG_derivation} for the derivation),
\begin{align}
	\hat{x}_\text{out} &= \hat{x}_\text{in} + \hat{\Delta}_{\text{CPG},x}, \label{eq:CPGxQRL}\\ 
	\hat{p}_\text{out} &= \hat{p}_\text{in} + 3 \gamma \hat{x}_\text{in}^2 
	+ \hat{\Delta}_{\text{CPG},p}\left(\gamma, \hat{x}_{\rm in}\right), \label{eq:CPGpQRL}
\end{align}
where  $\hat{\Delta}_{\text{CPG},x}$ and 
$\hat{\Delta}_{\text{CPG},p}\left(\gamma, \hat{x}_\text{in}\right)$ 
are noise terms with zero mean. Since this implementation of the CPG circuit consists of two macronode operations, the additional noise term for the $x$ quadrature has a variance corresponding to four units of the nullifier variance, 
$\langle [ \hat{\Delta}_{\text{CPG},x} ]^2 \rangle = 4\langle \hat{\delta}^2 \rangle$ for equal resource variances.
The additional noise term for the $p$ quadrature is much more complicated, as it depends on the ancilla state, the parameter $\gamma$, the input $x$ quadrature as well as the nullifier of the QRL. 
While $\hat{\Delta}_{\text{CPG},x}$ is Gaussian noise, $\hat{\Delta}_{\text{CPG},p}$ is non-Gaussian noise due to the nonlinear feedforward for $\gamma \neq 0$.
The explicit expression for 
$\hat{\Delta}_{\text{CPG},p}\left(\gamma, \hat{x}_\text{in}\right)$ 
can be found in Appendix~\ref{App:CPG_derivation}. 
It should also be noted that, due to the nonideal ancilla and the added noise in the macronode operations, an additional $p$-displacement $d_{\text{bias}}$ is required as shown in Fig.~\ref{fig4}(b) to ensure that the total additional noise has zero mean, consistent with the ideal CPG in Fig.~\ref{fig4}(a).

 Figure~\ref{fig4}(c) shows the experimental results of the outputs with a constant $\gamma = 0.05$. The means and variances for the $x$ and $p$ quadratures are plotted against the input amplitudes. In the right two panels, the input $x$-displacement $d_x$ is set to zero, and the input $p$-displacement $d_p$ is swept from $-5$ to $5$. In this setting, the mean of the output $p$ quadrature increases linearly, while the variance of the output $p$ quadrature, as well as the mean and variance of the $x$ quadrature, remain unchanged as indicated by Eqs.~\eqref{eq:CPGxQRL} and~\eqref{eq:CPGpQRL}. 
 
 In the left two panels of Fig.~\ref{fig4}(c), $d_p$ is set to zero and $d_x$ is swept from $-5$ to $5$. In this setting, the mean of the $x$ quadrature is proportional to $d_x$, while the variance of the $x$ quadrature remains unchanged. The $p$ quadrature exhibits more notable behavior because the output $p$ quadrature involves a quadratic term of the input $x$ quadrature. The mean of the output $p$ quadrature shows quadratic behavior, and the variance of the output $p$ quadrature also shows nonlinear behavior. The theoretical prediction curves and experimental data show good agreement. Minor deviations can be attributed to slight variations in the nullifier variances and finite phase accuracy.
 
Figure~\ref{fig4}(d) shows the $\gamma$ dependence for fixed input amplitudes. As indicated by Eqs.~\eqref{eq:CPGxQRL} and \eqref{eq:CPGpQRL}, the $x$ quadrature is independent of $\gamma$. On the other hand, the output $p$ quadrature depends strongly on $\gamma$. Specifically, the mean of the $p$ quadrature with $d_x=3$ increases linearly with $\gamma$, while the variances of the $p$ quadrature exhibit quadratic behavior. As in Fig.~\ref{fig4}(c), the theoretical prediction curves and experimental data show good agreement with minor deviations.

We also estimate the CPG parameter $\gamma$ from the experimental data, as shown in Fig.~\ref{fig4}(e). In this measurement, an EPR state is utilized, where we measure $\hat{p}_\text{out}$ and the reference quadrature $\hat{x}_\text{ref}$, and evaluate the correlation 
$\langle \hat{p}_\text{out} \hat{x}_\text{ref}^2 \rangle = 3\gamma \langle \hat{x}_\text{in}^2 \hat{x}_\text{ref}^2 \rangle$. 
By separately measuring the correlation between the input and reference modes, $\langle \hat{x}_\text{in}^2 \hat{x}_\text{ref}^2 \rangle$, we can determine $\gamma$ from the measurement outcomes. 
The applied parameter $\gamma_\text{ap}$ and the experimentally estimated parameter $\gamma_\text{est}$ show good agreement, with a linear fit yielding a slope of $1.03 \pm 0.01$.

Finally, we reconstruct the output Wigner functions, as shown in Fig.~\ref{fig4}(f). The figure compares the output state for $\gamma = 0.05$ with that for $\gamma = 0$. While the output for $\gamma = 0$ exhibits a Gaussian distribution, the output for $\gamma = 0.05$ demonstrates the characteristic non-Gaussian shape. For the tomography, measurements were performed across 136 distinct phases, each collecting $10^6$ data points. The state fidelity between the experimental result ($\gamma=0.05$) and the corresponding simulation is evaluated to be $99.61\% \pm 0.02\%$, achieving a near-unity value.

Overall, these characterizations confirm that NLFF works on the QRL, and the CPG circuit operates as designed. Along with the implementations of adaptive linear feedforward shown in Appendices~\ref{App:Teleportation} and~\ref{App:Squeezing} and modular feedforward in Appendix~\ref{App:ErrorCorrection}, these results demonstrate the versatility of real-time adaptive feedforward on the QRL, significantly expanding the computational capability toward applications such as GKP qubit error correction and non-Gaussian operations. In the current system, however, genuine quantum non-Gaussianity is not achieved due to the Gaussian ancillae.  
To achieve quantum non-Gaussianity, high-quality non-Gaussian ancilla states and low nullifier variances in the QRL are required. These requirements are discussed in Sec.~\ref{sec:conclusion} as well as in Appendix~\ref{App:NLS}. Furthermore, a possible optical setup for non-Gaussian state injection is shown in Appendix~\ref{App:SetupForTwoPorts}.

\section{Example of multiple cubic phase gate circuits}
 \label{sec:multipleCPG}

A major advantage of implementing the CPG on the QRL architecture is the straightforward realization of multiple-CPG circuits, albeit with finite-squeezing noise accumulation. This capability is crucial because it enables the implementation of higher-order nonlinear gates~\cite{marek2018general,hanamura2024implementing} and the realization of universal quantum computing~\cite{budinger2024all}. In this section, we implement a circuit containing multiple CPGs to demonstrate the capabilities of our platform. In particular, we consider a nonlinear unitary operation for binary coherent state discrimination as a concrete example of a multiple-CPG circuit. First, we formulate the problem of binary coherent state discrimination, introduce the corresponding nonlinear unitary, and propose an efficient decomposition using CPGs. Finally, we present the experimental implementation and results.

\subsection{Theoretical background and proposed implementation of nonlinear unitary for coherent state discrimination}

\begin{figure*}
\centering
	\includegraphics[scale=1.0]{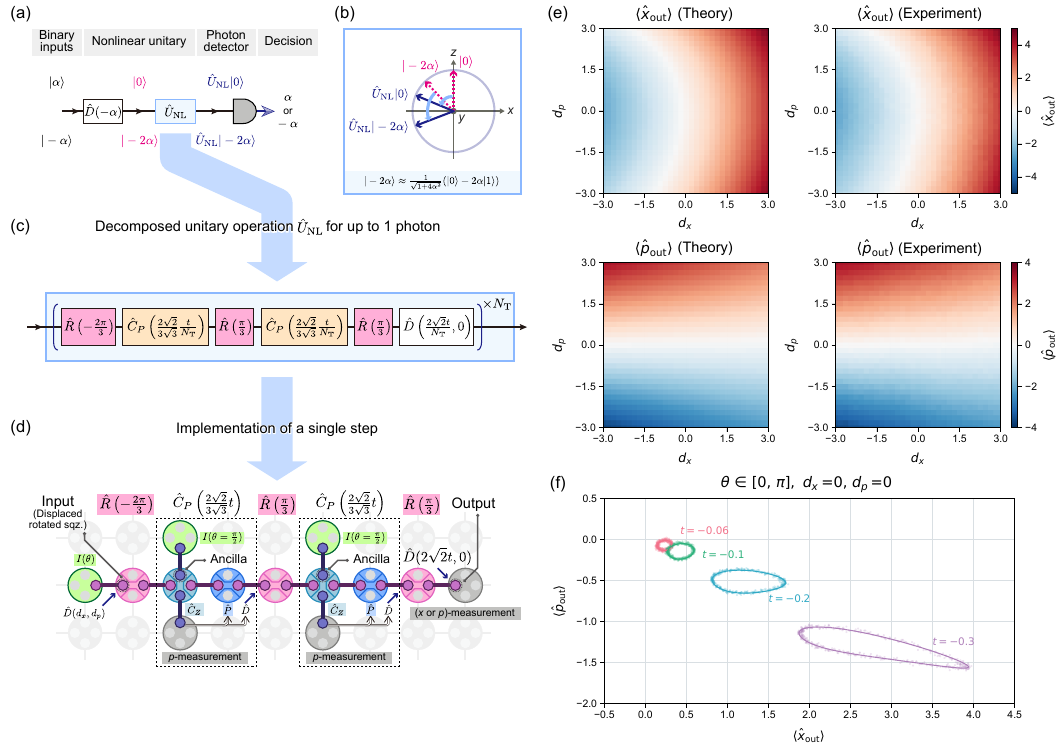}
	\caption{Implementation of the nonlinear unitary operation for binary coherent state discrimination using multiple CPGs. 
	(a) Problem setting for binary coherent state discrimination. 
	(b) Representation of the target unitary operation as a rotation on the Bloch sphere. 
	(c) Suzuki--Trotter decomposition of the target unitary using CPGs. 
	(d) Implementation of the single-step unitary on the QRL. 
	(e) Theoretical predictions (left) and experimental results (right) for the output quadrature means as functions of the input displacements $(d_x,d_p)$ at $t=-0.06$.
	(f) 
	Trajectories of the output quadrature means obtained by scanning the input initialization angle $\theta$ from $0$ to $\pi$ for several values of $t$, with $d_x=d_p=0$. Dots show the experimental data, and solid curves show fits using the model in Appendix~\ref{App:Sasaki_fit}. 
	}
\label{fig5}
\end{figure*}

The problem of binary coherent state discrimination is a fundamentally important and well-studied task in optical communication, where optimal discrimination can be achieved with the so-called Dolinar receiver~\cite{Dolinar1973}. While the Dolinar receiver relies on real-time feedback control and photon detection, its direct realization remains experimentally demanding. An alternative method was proposed by Sasaki and Hirota~\cite{sasaki1996optimum}, where a unitary operation is applied prior to photon detection to enhance the discrimination probability, as shown in Fig.~\ref{fig5}(a). In this scheme, two coherent states $|\alpha\rangle$ and $|-\alpha\rangle$ are first displaced such that they become $|0\rangle$ and $|-2\alpha\rangle$. The unitary operation is then applied, followed by photon detection to determine whether the input state was $|\alpha\rangle$ or $|-\alpha\rangle$.
While this unitary operator is highly nonlinear and challenging to implement, its realization using multiple CPGs was proposed in Ref.~\cite{warke2024photonic}. We follow their general approach, but provide a more efficient decomposition of this unitary operator using CPGs. 

First, following Ref.~\cite{warke2024photonic}, we focus on the low-photon-number regime with at most a single photon. Since binary coherent state discrimination is practically relevant when two coherent states have significant overlap at low photon numbers, this truncation is well justified.
In this regime, the displaced coherent state $\left|-2\alpha\right\rangle$ is approximated as  $\left|-2\alpha\right\rangle\simeq \left|0 \right\rangle -2\alpha \left|1 \right\rangle$ up to normalization. The generator $\hat{K}$ for the unitary operation $\hat{U}_\text{NL}=\exp ( \hat{K} t )$ is given by \cite{sasaki1996optimum,warke2024photonic},
\begin{align}
	\hat{K} =& - \hat{a} + \hat{a}^\dagger + \hat{a}^\dagger\hat{a}^2 - (\hat{a}^\dagger)^2\hat{a},  
\end{align}
where $\hat{a}$ is an annihilation operator with $\hat{a} = (\hat{x} + i \hat{p})/\sqrt{2}$.
This generator reduces to a third-order operator, which can be implemented using CPGs. Before discussing its decomposition into multiple CPGs, we provide an intuitive interpretation of the operation induced by this generator. We consider the two-dimensional subspace spanned by the zero-photon state $\left| 0\right\rangle$ and the one-photon state $\left| 1\right\rangle$. Within this subspace, the generator acts as $\hat{K} \left| 0\right\rangle = \left| 1\right\rangle$ and $\hat{K} \left| 1\right\rangle = -\left| 0\right\rangle$. Thus, the operation is closed within this subspace and induces a rotation around the $y$-axis on the Bloch sphere, satisfying
$\hat{K} = \left| 1 \right\rangle \left \langle 0 \right| - \left| 0 \right\rangle \left \langle 1 \right| = -i\hat{\sigma}_y$ where $\hat{\sigma}_y$ is the Pauli Y operator. This is illustrated in Fig.~\ref{fig5}(b). The zero-photon state and the truncated coherent state $\left|-2\alpha\right\rangle\simeq \left|0 \right\rangle -2\alpha \left|1 \right\rangle$ are rotated around the $y$-axis of the Bloch sphere. The rotation angle is chosen such that the separation between these two states along the $z$-axis is maximized prior to photon detection. 

To decompose this operation into multiple CPGs, we first rewrite the generator in terms of quadratures~\cite{warke2024photonic},
\begin{align}
	\hat{K} = i \left( - 2\sqrt{2}\hat{p} + \tfrac{\sqrt{2}}{4} ( 2\hat{p}^3 + \hat{x}^2 \hat{p} + \hat{p} \hat{x}^2)
	\right).
\end{align}
Thus the corresponding unitary operator is given by
\begin{align}
	\hat{U}_\text{NL} =  \exp \Bigl[
									it 
									\Bigl( - 2\sqrt{2}\hat{p} + \tfrac{\sqrt{2}}{4} ( 2\hat{p}^3 + \hat{x}^2 \hat{p} + \hat{p} \hat{x}^2) 
									\Bigr)
								\Bigr]. \label{eq:UNL_xp_original}
\end{align}
Here, $t$ represents the effective interaction time governing the strength of the nonlinear operation, which is given by \cite{sasaki1996optimum}:
\begin{align}
	t= -\arctan\sqrt{ 
	\frac{\sqrt{1 - e^{-4|\alpha|^2 }} - 1 + e^{-4|\alpha|^2 }}
	{\sqrt{1 - e^{-4|\alpha|^2 }} + 1 - e^{-4|\alpha|^2 }}
	}.
\end{align}
 
For later comparison with experimental results, we also derive the quadrature evolution in the Heisenberg picture:
\begin{align}
	\hat{U}_\text{NL}^\dagger \, \hat{x} \, \hat{U}_\text{NL} &=
		\hat{x} +
		\tfrac{t}{\sqrt{2}} \bigl( 4-\hat{x}^2-3\hat{p}^2
							\bigr) +
		\mathcal{O}(t^2),
	\label{eq:UNL_x_HeisenbergPic} \\
	\hat{U}_\text{NL}^\dagger \, \hat{p} \, \hat{U}_\text{NL} &=
		\hat{p} +
		\tfrac{t}{\sqrt{2}} \bigl( \hat{x}\hat{p} +\hat{p}\hat{x}
							\bigr) +
		\mathcal{O}(t^2),
	\label{eq:UNL_p_HeisenbergPic}
\end{align}
which are obtained using the Baker-Campbell-Hausdorff (BCH) formula.

We now consider how to realize this operation, $\hat{U}_\text{NL}$, using multiple CPGs. While a decomposition into four CPGs (including one in the $p$ basis) was derived in Ref.~\cite{warke2024photonic}, we propose a more resource-efficient decomposition that requires only two CPGs along with phase rotations. By rewriting the cubic terms in Eq.~\eqref{eq:UNL_xp_original}, $\hat{U}_\text{NL}$ can be decomposed as
\begin{align} 
	\hat{U}_\text{NL} 
	&=  \exp \biggl[
	it \Bigl( - 2\sqrt{2}\hat{p} + 
	        \tfrac{ \sqrt{2} }{4} 
	              \Bigl( 
	                    \bigl( \hat{p} + \tfrac{\hat{x}}{\sqrt{3}}  \bigr)^3  
	                    + \bigl( \hat{p} - \tfrac{\hat{x}}{\sqrt{3}}  \bigr)^3  
                  \Bigr) 
	    \Bigr)
	\biggr] \notag \\
	&=  \exp \left[
	it \left( - 2\sqrt{2}\hat{p} + 
			\tfrac{ 2\sqrt{2} }{3\sqrt{3}} 
			\left( \hat{x}_{-\pi/3}^3 + \hat{x}_{-2\pi/3}^3 \right) 
		\right)
	\right] \notag \\
	&=  \hat{D}(2\sqrt{2} t,0) \hat{C}_{P}\left( -\tfrac{\pi}{3}, \tfrac{ 2\sqrt{2} }{3\sqrt{3}} t \right)
		\hat{C}_{P}\left( -\tfrac{2\pi}{3}, \tfrac{ 2\sqrt{2} }{3\sqrt{3}} t \right)
		\notag \\ & \quad + \mathcal{O}(t^2) \notag \\
	&=  \hat{D}(2\sqrt{2} t,0) 
				\hat{R}\left(\tfrac{\pi}{3} \right)
				 \hat{C}_{P}\left( \tfrac{ 2\sqrt{2} }{3\sqrt{3}} t \right) 
				 \hat{R}\left( \tfrac{\pi}{3} \right)
		\notag \\
	& \quad \times
		\hat{C}_{P}\left(\tfrac{ 2\sqrt{2} }{3\sqrt{3}} t \right)
		\hat{R}\left(-\tfrac{2\pi}{3} \right)
	+ \mathcal{O}(t^2),
\end{align}
where $\hat{x}_\theta = \hat{x} \cos\theta - \hat{p} \sin\theta$ represents the rotated quadrature operator. Here, the rotated CPG is defined as $\hat{C}_P(\theta, \gamma) \equiv \exp(i\gamma \hat{x}_\theta^3) = \hat{R}(-\theta) \exp(i\gamma \hat{x}^3) \hat{R}(\theta)$, with the standard CPG denoted by $\hat{C}_P(\gamma) \equiv \hat{C}_P(0, \gamma)$. Furthermore, for larger $|t|$, an $N_\text{T}$-step Suzuki--Trotter decomposition can be expressed as
\begin{align} 
	\hat{U}_\text{NL} 
	&= 
	\left[
	 \hat{D}\left( \tfrac{2\sqrt{2} t}{N_\text{T}},0 \right) 
	\hat{R}\left(\tfrac{\pi}{3} \right)
	\hat{C}_{P}\left( \tfrac{ 2\sqrt{2} }{3\sqrt{3}} \tfrac{t}{N_\text{T}} \right) 
	\hat{R}\left( \tfrac{\pi}{3} \right)
	\right. \notag \\
	& \left. \quad \times
	\hat{C}_{P}\left(\tfrac{ 2\sqrt{2} }{3\sqrt{3}} \tfrac{t}{N_\text{T}} \right)
	\hat{R}\left(-\tfrac{2\pi}{3} \right)
	\right]^{N_\text{T}}
	+ \mathcal{O}\left( \tfrac{t^2}{N_\text{T}} \right).
\end{align}
The corresponding circuit configuration is illustrated in Fig.~\ref{fig5}(c). 
We note that an alternative $N_\text{T}$-step symmetric Suzuki--Trotter decomposition providing higher precision with an error scaling of $\mathcal{O}(t^3/N_\text{T}^2)$ is presented in Appendix~\ref{App:Sasaki_symmetric}.

\subsection{Experimental implementation on the QRL architecture}

In this subsection, we present an experimental implementation of a single-step circuit of the decomposed nonlinear unitary on the QRL.
Since the current system employs Gaussian ancillae, our primary focus here is to demonstrate the capability to execute multiple-CPG circuits on the QRL, rather than to realize the full nonlinear unitary for binary coherent state discrimination. Accordingly, we implement a single step of the decomposition, as shown in Fig.~\ref{fig5}(d).

To characterize this operation, we evaluate the mean values of the output quadratures and compare them with the corresponding theoretical predictions. Although a complete characterization would require full quantum process tomography or the measurement of all higher-order moments,  the primary non-Gaussian effect of the operation is directly captured by the deterministic nonlinear shifts in the first moments, as described by Eqs.~\eqref{eq:UNL_x_HeisenbergPic} and \eqref{eq:UNL_p_HeisenbergPic}. Since rigorous characterization methods for continuous-variable non-Gaussian operations remain largely underdeveloped, and a full analysis is challenging due to noisy output states resulting from Gaussian ancillae and finite nullifier noise, a comprehensive analysis is left for future work.	

Figure~\ref{fig5}(e) shows the output quadrature means $\left\langle \hat{x}_\text{out} \right\rangle$ and $\left\langle \hat{p}_\text{out} \right\rangle$ as functions of the input displacement amplitudes $(d_x,d_p)$ for an input displaced $p$-squeezed state. Here, the parameter $t$ is set to $t=-0.06$, which corresponds to a single step for discriminating states with $\alpha = 0.2$ under a 10-step Suzuki--Trotter decomposition. Note that, in this subsection, $t$ denotes the single-step parameter rather than the total interaction parameter. Taking the expectation values of Eqs.~\eqref{eq:UNL_x_HeisenbergPic} and \eqref{eq:UNL_p_HeisenbergPic}, the output means are given by 
\begin{align}
	\left\langle \hat{x}_\text{out} \right\rangle &=
	d_x +
	\tfrac{t}{\sqrt{2}} \bigl( 4 - d_x^2 - 3 d_p^2 -\sigma_{\text{in},x}^2 -3 \sigma_{\text{in},p}^2
	\bigr),
	\label{eq:UNL_x_HeisenbergPic_avg} \\
	\left\langle \hat{p}_\text{out} \right\rangle &=
	d_p +
	\sqrt{2}t \bigl( d_x d_p + \sigma_{\text{in},xp}
	\bigr),
	\label{eq:UNL_p_HeisenbergPic_avg}
\end{align}
where terms of $\mathcal{O}(t^2)$ are neglected. Here, $\sigma_{\text{in},x}^2$ and $\sigma_{\text{in},p}^2$ denote the $x$- and $p$-quadrature variances of the input state, while the covariance term 
$\sigma_{\text{in},xp}=\tfrac{1}{2}\langle \hat{x} \hat{p} + \hat{p} \hat{x} \rangle - d_x d_p$ is zero for the $p$-squeezed state input. 

The left panels of Fig.~\ref{fig5}(e) display the theoretical predictions accounting for finite-squeezing effects (see Appendix~\ref{App:multiple_CPG_means}), while the right panels show the corresponding experimental results. As expected, the output $p$-quadrature mean varies linearly with respect to either $d_x$ or $d_p$ individually, whereas the output $x$-quadrature mean exhibits quadratic dependence on both $d_x$ and $d_p$. These characteristics provide signatures of the single-step  nonlinear unitary circuit, and the experimental results demonstrate good agreement with the theoretical predictions.

To examine the operation for different values of $t$, we next set the input displacements to zero ($d_x = d_p = 0$) and instead rotate the input squeezed state by an angle $\theta$, such that
\begin{align}
	\sigma_{\text{in},x}^2 (\theta) & = \sigma_{\text{in},\text{asq}}^2  \cos^2\theta +
								\sigma_{\text{in},\text{sq}}^2  \sin^2 \theta, 
\\
	\sigma_{\text{in},p}^2 (\theta) &  = \sigma_{\text{in},\text{asq}}^2 \sin^2\theta +
								\sigma_{\text{in},\text{sq}}^2  \cos^2 \theta, 
\\ 
	\sigma_{\text{in},xp} (\theta) &  = \left( \sigma_{\text{in},\text{asq}}^2 
							-\sigma_{\text{in},\text{sq}}^2 
								\right) \sin \theta \cos \theta, 
\end{align}
where $\sigma_{\text{in},\text{sq}}^2$ and $\sigma_{\text{in},\text{asq}}^2$ denote the squeezed and anti-squeezed quadrature variances of the input state, respectively. Substituting these expressions into Eqs.~\eqref{eq:UNL_x_HeisenbergPic_avg} and \eqref{eq:UNL_p_HeisenbergPic_avg}, the output quadrature means simplify to
\begin{align}
	\left\langle \hat{x}_\text{out} \right\rangle &=
	\mathcal{A}t  \cos 2\theta + \mathcal{B}t,
	\label{eq:UNL_x_HeisenbergPic_avg_rot} 
\\
	\left\langle \hat{p}_\text{out} \right\rangle &=
	\mathcal{A}t \sin 2\theta,
	\label{eq:UNL_p_HeisenbergPic_avg_rot}
\\
	\mathcal{A} &\equiv 
			\tfrac{1}{\sqrt{2}} (\sigma_{\text{in},\text{asq}}^2
							  -  \sigma_{\text{in},\text{sq}}^2 ),
\\
	\mathcal{B} &\equiv 
						  \tfrac{1}{\sqrt{2}} \bigl[
   							4 - 2 (\sigma_{\text{in},\text{asq}}^2
   									 +  \sigma_{\text{in},\text{sq}}^2 )
												\bigr].
\end{align}
These equations show that the trajectory of the output quadrature means in phase space forms a circle with a radius $|\mathcal{A}t|$ and an offset $\mathcal{B}t$ along the $x$-axis. Figure~\ref{fig5}(f) presents the experimental trajectories along with theoretical fits for various values of $t$. 
For larger values of $|t|$, the first-order approximation in $t$ used above is no longer accurate, causing the trajectories to deviate from ideal circles. The theoretical fitting is indeed performed using the more comprehensive model detailed in Appendix~\ref{App:Sasaki_fit}. The experimental trajectories exhibit the expected circular behavior, and the parameters $t_\text{exp}$ obtained from the fits show good agreement with the target $t$ values, with a linear fit yielding a slope of $1.004 \pm 0.005$.

Through these analyses, we confirm that NLFF operates as designed within a multiple-CPG circuit corresponding to a single decomposition step. While realizing the nonlinear unitary for binary coherent state discrimination requires non-Gaussian ancilla states, lower nullifier variances, and scaling up to multiple decomposition steps, these results demonstrate the capability to execute sequential NLFF on the QRL architecture. This capability paves the way toward higher-order nonlinear gates and  large-scale universal quantum computing.

\section{Discussion and Conclusion}
\label{sec:conclusion}

In this paper, we have demonstrated NLFF on the QRL architecture, using the CPG circuit as a primary example. We investigated the circuit operation over various input amplitudes and CPG parameters $\gamma$. The tomographically reconstructed output states clearly exhibit non-Gaussian features. Furthermore, as a demonstration of multiple-CPG circuits, we presented a circuit implementing a single step of a nonlinear unitary operation designed for binary coherent state discrimination. Specifically, we proposed a resource-efficient two-CPG implementation for a single step of the decomposed unitary. The output quadrature means were evaluated and showed good agreement with theoretical predictions. By analyzing the interaction parameter $t$, we confirmed that the target setting is consistent with the experimentally estimated value (with a fitted slope of $1.004 \pm 0.005$). While these demonstrations are currently limited to the classical non-Gaussian regime, NLFF significantly broadens the capabilities of the continuous-variable quantum computing platform.

NLFF represents an important step toward universal analog quantum computing.
Beyond enabling the CPG, which completes a universal gate set when combined with Gaussian operations~\cite{lloyd1999quantum}, NLFF facilitates the implementation of higher-order nonlinear gates~\cite{marek2018general,hanamura2024implementing}. It also opens up a wide range of practical applications. 
For instance, while continuous-variable quantum approximate optimization algorithms (CV-QAOA) have been demonstrated for quadratic cost functions~\cite{yokoyama2026CVQAOA}, NLFF enables the extension to higher-order cost functions~\cite{verdon2019quantum}. Similarly, NLFF enables a nonlinear activation function in continuous-variable quantum neural networks (CV-QNNs)~\cite{killoran2019continuous}. Furthermore, NLFF provides a foundational building block for fault-tolerant quantum computing (FTQC) based on GKP qubits~\cite{gottesman2001encoding} on the QRL architecture (see Appendix~\ref{App:ErrorCorrection} for the implementation of modular feedforward in a simplified error correction circuit).

Several important avenues for future work remain. One of the challenges is the comprehensive characterization and benchmarking of continuous-variable gates. While randomized benchmarking is well established in qubit-based systems~\cite{knill2008randomized}, extending such frameworks to CV operations is not straightforward due to the infinite-dimensional Hilbert space. In particular, non-Gaussian operations are significantly more challenging to quantify than Gaussian operations, which are fully characterized by their first- and second-order moments~\cite{weedbrook2012gaussian}. Developing rigorous protocols to characterize general continuous-variable non-Gaussian operations therefore represents a crucial and active direction for future research.

 An even more critical challenge is incorporating non-Gaussian ancilla states into the QRL architecture. A potential optical setup for this purpose is discussed in Ref.~\cite{yokoyama2025afullstack}, where an optical switch is employed to inject probabilistically generated non-Gaussian states into the QRL. Highly efficient generation of high-fidelity non-Gaussian ancilla states, combined with precisely synchronized switching into the QRL, represents a crucial next milestone. Furthermore, for protocols such as binary coherent state discrimination, two optical switches may be required to independently manage the input-output and ancilla ports. A schematic of this proposed configuration is presented in Appendix~\ref{App:SetupForTwoPorts}.

Even with successful non-Gaussian state injection into the QRL, achieving genuine quantum non-Gaussian operations is not automatically guaranteed. Process noise arising from a finite nullifier degrades the output state, making it necessary to evaluate the threshold required to surpass the Gaussian regime. For the case of the CPG, the quantum non-Gaussianity of the output state can be characterized by its nonlinear squeezing, the variance of $\hat{p} - 3\gamma \hat{x}^2$~\cite{sakaguchi2023nonlinear}, in comparison to the limit attainable using optimized Gaussian states. As analyzed in Appendix~\ref{App:NLS}, there exists an optimal nonlinear squeezing level of the ancilla state for a given QRL nullifier level to overcome this Gaussian limit. Specifically, the minimum QRL nullifier level required to reach the Gaussian limit is found to be $-12.9$~dB, attained at $\gamma =0.061$ with $-7.1$~dB of ancilla nonlinear squeezing.  For a $-15$~dB nullifier level, which corresponds to the most strongly squeezed state reported to date~\cite{vahlbruch2016detection}, $-2.7$~dB of ancilla nonlinear squeezing is required to reach the Gaussian limit for $\gamma=0.081$. In contrast, the highest nonlinear squeezing reported to date without postprocessing is $-0.58$~dB~\cite{konno2021nonlinear}. Further experimental advancements will therefore be required to bridge this gap and achieve genuine quantum non-Gaussian operations in the QRL architecture.

Overall, the successful demonstration of NLFF on the QRL architecture marks a key milestone for CV quantum technologies. By bridging a deterministic large-scale system with nonlinear feedforward capabilities, this work lays a foundation for non-Gaussian CV quantum computing platforms. Combined with future advancements in high-fidelity ancilla generation and rigorous gate characterization, the QRL architecture holds strong promise for realizing universal CV quantum computing.

\begin{acknowledgments}
	This work was supported by JST (Moonshot R\&D Program) Japan Grant Numbers JPMJMS2064 and JPMJMS256I, the UTokyo Foundation, and donations from Nichia Corporation of Japan.
	H.N. acknowledges financial support from The Forefront Physics and Mathematics Program to Drive Transformation (FoPM). W.A. and H.N. acknowledge funding from the Japan Society for the Promotion of Science KAKENHI (Nos. 23K13040 and 24KJ0745).
\end{acknowledgments}

\appendix

\section{Feedforward coefficients} \label{App:FFcoefs}
In this appendix, we summarize the feedforward coefficients, 
 $\boldsymbol{F}_{k}(\boldsymbol{\theta}_k,\boldsymbol{\theta}_{k-1})$, $\boldsymbol{G}_{k}(\boldsymbol{\theta}_k,\boldsymbol{\theta}_{k-N})$, and $\boldsymbol{H}_k(\boldsymbol{\theta}_k)$ 
in Eq.~\eqref{eq:FF_mk}. The derivations can be found in Ref.~\cite{yokoyama2025afullstack}. 

\begin{align}
	\boldsymbol{F}_k
	&=
	\left[
	\text{diag}(\sin \boldsymbol{\theta}_k)
	\boldsymbol{B}
	\boldsymbol{e}_2
	\boldsymbol{e}_1^{\mathrm T}
	+
	\text{diag}(\cos \boldsymbol{\theta}_k)
	\boldsymbol{B}
	\boldsymbol{e}_2
	\boldsymbol{e}_2^{\mathrm T}
	\right]
	\boldsymbol{E}_{k-1},
	\\
	\boldsymbol{G}_k
	&=
	\left[
	\text{diag}(\sin \boldsymbol{\theta}_k)
	\boldsymbol{B}
	\boldsymbol{e}_4
	\boldsymbol{e}_3^{\mathrm T}
	+
	\text{diag}(\cos \boldsymbol{\theta}_k)
	\boldsymbol{B}
	\boldsymbol{e}_4
	\boldsymbol{e}_4^{\mathrm T}
	\right]
	\boldsymbol{E}_{k-N},
	\\
	\boldsymbol{H}_k
	& =
	\text{diag}(\sin \boldsymbol{\theta}_k)
	\boldsymbol{B}\left(
	\boldsymbol{e}_2
	\boldsymbol{e}_1^{\mathrm T}
	+
	\boldsymbol{e}_4
	\boldsymbol{e}_3^{\mathrm T} \right)
	\notag \\
	&+
	\text{diag}(\cos \boldsymbol{\theta}_k)
	\boldsymbol{B}\left(
	\boldsymbol{e}_2
	\boldsymbol{e}_2^{\mathrm T}
	+
	\boldsymbol{e}_4
	\boldsymbol{e}_4^{\mathrm T} \right).
\end{align}
Here, to express these coefficients we define the following additional equations.
\begingroup
\allowdisplaybreaks[2]
\begin{align}
	\boldsymbol{B} &=
	\frac{1}{2}
	\begin{pmatrix}
		1 & 1 & -1 & -1\\
		-1 & 1 & 1 & -1\\
		1 & 1 & 1 & 1\\
		-1 & 1 & -1 & 1
	\end{pmatrix},\\
	\boldsymbol{E}_k &= 
	(\boldsymbol{B}_0^{-1} \otimes \boldsymbol{I}_2)
	\begin{pmatrix}
		\boldsymbol{L}(\theta_k^\text{A}, \theta_k^\text{B})  & \boldsymbol{0} \\
		\boldsymbol{0} & \boldsymbol{L}(\theta_k^\text{C}, \theta_k^\text{D}) \\
	\end{pmatrix},\\
	\boldsymbol{B}_0 &=
	 \frac{1}{\sqrt{2}}
	\begin{pmatrix}
		1 & -1 \\
		1 & 1
	\end{pmatrix}, \\
		\boldsymbol{I}_2 &=
	\begin{pmatrix}
		1 & 0 \\
		0 & 1
	\end{pmatrix}, \\
	\boldsymbol{L}(\theta_1, \theta_2) &=
	\frac{\sqrt{2}}{\sin(\theta_2 - \theta_1)}
	\begin{pmatrix}
		\cos \theta_2 & \cos \theta_1 \\
		\sin \theta_2 & \sin \theta_1 \\
	\end{pmatrix}, \\	
	\boldsymbol{e}_1 &= (1, 0,0,0 )^{\mathrm T}, \\
	\boldsymbol{e}_2 &= (0, 1,0,0 )^{\mathrm T}, \\
	\boldsymbol{e}_3 &= (0, 0,1,0 )^{\mathrm T}, \\
	\boldsymbol{e}_4 &= (0, 0,0,1 )^{\mathrm T}, \\
	\text{diag}(\sin \boldsymbol{\theta}_k) &= \text{diag}(\sin \theta_k^\text{A}, \sin \theta_k^\text{B}, \sin \theta_k^\text{C}, \sin \theta_k^\text{D}), \\
	\text{diag}(\cos \boldsymbol{\theta}_k) &= \text{diag}(\cos \theta_k^\text{A}, \cos \theta_k^\text{B}, \cos \theta_k^\text{C}, \cos \theta_k^\text{D}).
\end{align}
\endgroup

\section{Detailed analysis of the CPG}
\label{App:CPG_derivation}

\subsection{The ideal CPG circuit in Fig.~\ref{fig4}(a)}
\label{App:CPG_ideal}

\begin{figure}[h]
    \centering
    \includegraphics[scale=1]{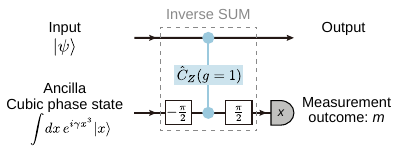}
    \caption{Schematic of the ideal CPG circuit before feedforward correction, consisting of an ancillary CPS, an inverse SUM gate, and an $x$-quadrature measurement.}
    \label{fig6}
\end{figure}

Here, we derive the feedforward operations for the ideal CPG circuit shown in Fig.~\ref{fig4}(a).
Figure~\ref{fig6} shows the circuit before feedforward. An inverse SUM gate couples the input to an ancillary cubic phase state, after which we measure the ancilla in the $x$ basis.
The inverse SUM gate is given by
$\hat C_N^{-1} = e^{i\hat x_1\hat p_2}
= \hat R_2(\pi/2)e^{i\hat x_1\hat x_2}\hat R_2(-\pi/2)$,
and can be implemented using a controlled-$Z$ gate,
$\hat C_Z(g=1)=e^{i\hat x_1\hat x_2}$, and phase rotations by $\pm\pi/2$.
The subscripts denote the mode indices.
The input state is expressed in the position basis as
$|\psi\rangle_1=\int dx\,\psi(x)|x\rangle_1$,
where $\psi(x)$ is its wave function.
The ideal, unnormalizable CPS is formally expressed as
$|\mathrm{CPS}\rangle_2=\int dx\,e^{i\gamma x^3}|x\rangle_2$,
where $\gamma$ is the cubic phase parameter.

The joint state after the inverse SUM gate is
\begin{align}
&\hat C_N^{-1}|\psi\rangle_1|\mathrm{CPS}\rangle_2 \nonumber\\
&=\iint dx\,dx'\,\psi(x)e^{i\gamma x'^3}
\hat C_N^{-1}|x\rangle_1|x'\rangle_2 \nonumber\\
&=\iint dx\,dx'\,\psi(x)e^{i\gamma x'^3}
|x\rangle_1|x'-x\rangle_2 \nonumber\\
&=\iint dx\,dm\,\psi(x)e^{i\gamma(m+x)^3}
|x\rangle_1|m\rangle_2 \nonumber\\
&=\int dm\,e^{i\gamma m^3}
\!\!
\underbrace{e^{i3\gamma m^2\hat x_1}}_{\hat D_1(0,3\gamma m^2)}
\underbrace{e^{i3\gamma m\hat x_1^2}}_{\hat P_1(3\gamma m)}
e^{i\gamma\hat x_1^3}|\psi\rangle_1|m\rangle_2.
\end{align}
Here, $\hat D(0,p)=e^{ip\hat x}$ and
$\hat P(\kappa)=e^{i\kappa\hat x^2}$ denote the momentum displacement
and X-invariant shear gates, respectively.
Therefore, applying the feedforward operation
$\hat D_1(0,-3\gamma m^2)\hat P_1(-3\gamma m)$,
conditioned on the measurement outcome $m$, yields
\begin{align}
|\psi_{\mathrm{out}}\rangle_1
=e^{i\gamma m^3}e^{i\gamma\hat x_1^3}|\psi\rangle_1.
\end{align}
Up to the measurement-dependent global phase $e^{i\gamma m^3}$,
the output state is equivalent to that obtained by applying the ideal CPG ($e^{i\gamma\hat x^3}$) to the input state.

\subsection{Noise analysis of the CPG circuit on the QRL in Fig.~\ref{fig4}(b)}
\label{App:CPG_QRL}

In this subsection, we derive the output quadrature moments of the CPG circuit shown in Fig.~\ref{fig4}(b), including the effects of a nonideal ancilla and finite squeezing of the QRL resource.
All output moments are averaged over the measurement outcomes after feedforward.
We use the symmetrized covariance
\begin{align}
    \operatorname{Cov}(\hat A,\hat B)
    =\frac{1}{2}\left\langle
        \left\{\hat A-\langle\hat A\rangle,
        \hat B-\langle\hat B\rangle\right\}
    \right\rangle,
\end{align}
where $\{\hat A,\hat B\}=\hat A\hat B+\hat B\hat A$ is the anticommutator and
$\operatorname{Var}(\hat A)=\operatorname{Cov}(\hat A,\hat A)$.
For each mode $k$, we define
\begin{subequations}
\begin{align}
    \mu_{k,x}&=\langle\hat x_k\rangle,
    &\mu_{k,p}&=\langle\hat p_k\rangle,\\
    \sigma_{k,x}^2&=\operatorname{Var}(\hat x_k),
    &\sigma_{k,p}^2&=\operatorname{Var}(\hat p_k),\\
    \sigma_{k,xp}&=\operatorname{Cov}(\hat x_k,\hat p_k).
\end{align}
\end{subequations}
For each QRL resource mode $j \in \{\mathrm{A}, \mathrm{B}, \mathrm{C}, \mathrm{D}\}$, we denote the squeezed and anti-squeezed quadrature variances by $\sigma_{j,\mathrm{sq}}^2$ and $\sigma_{j,\mathrm{asq}}^2$, respectively. Note that we use a vacuum variance of $1/2$.

We assume that the input, ancilla, and QRL resources are initially independent.
The components of the additive macronode noise vector $\hat{\boldsymbol{\Delta}}_k$ in Eq.~\eqref{eq:QRL_operation} are mutually independent, zero-mean Gaussian noise operators.
They commute with one another, so their covariance matrix can be written without symmetrization as
\begin{align}
	\left \langle \hat{\boldsymbol{\Delta}}_k (\hat{\boldsymbol{\Delta}}_k )^\text{T} \right \rangle
    =2\,\operatorname{diag}\!\left(
        \sigma_{\mathrm{B},\mathrm{sq}}^2,
        \sigma_{\mathrm{A},\mathrm{sq}}^2,
        \sigma_{\mathrm{D},\mathrm{sq}}^2,
        \sigma_{\mathrm{C},\mathrm{sq}}^2
    \right).
\end{align}

Let $\hat x_{\mathrm{in}}$ and $\hat p_{\mathrm{in}}$ denote the input quadratures, and $\hat x_{\mathrm{anc}}$ and $\hat p_{\mathrm{anc}}$ the ancillary quadratures entering the controlled-$Z$ gate.
The ancilla is a zero-mean $x$-squeezed Gaussian state with
$\sigma_{\mathrm{anc},xp}=0$.
Its quadrature variances after initialization on the QRL are \cite{yokoyama2025afullstack}
\begin{subequations}
\label{eq:CPG_ancilla_initialization}
\begin{align}
    \sigma_{\mathrm{anc},x}^2
    &=2\left\langle(\hat\delta^{\mathrm B})^2\right\rangle
    =2\sigma_{\mathrm{B},\mathrm{sq}}^2,\\
    \sigma_{\mathrm{anc},p}^2
    &=\frac{\sigma_{\mathrm{A},\mathrm{sq}}^2
             +\sigma_{\mathrm{B},\mathrm{asq}}^2}{2}.
\end{align}
\end{subequations}
To allow subsequent applications to concatenated CPG circuits, we consider an arbitrary input state, not necessarily Gaussian, with means $(\mu_{\mathrm{in},x},\mu_{\mathrm{in},p})$ and covariances $(\sigma_{\mathrm{in},x}^2, \sigma_{\mathrm{in},p}^2,\sigma_{\mathrm{in},xp})$.
The moments required below are assumed to be finite.
For the initialization shown in Fig.~\ref{fig4}(b), these quantities are \cite{yokoyama2025afullstack}
\begin{subequations}
\label{eq:CPG_input_initialization}
\begin{align}
    \mu_{\mathrm{in},x}&=d_x, \\
    \mu_{\mathrm{in},p}&=d_p,\\
    \sigma_{\mathrm{in},x}^2
    &=\frac{\sigma_{\mathrm{C},\mathrm{asq}}^2
             +\sigma_{\mathrm{D},\mathrm{sq}}^2}{2},\\
    \sigma_{\mathrm{in},p}^2
    &=2\left\langle(\hat\delta^{\mathrm C})^2\right\rangle
    =2\sigma_{\mathrm{C},\mathrm{sq}}^2,\\
    \sigma_{\mathrm{in},xp}&=0.
\end{align}
\end{subequations}

The controlled-$Z$ operation on the macronode gives
\begin{subequations}
\begin{align}
    \hat x_{\mathrm{anc}}'
    &=\hat x_{\mathrm{anc}}+\hat\Delta_{C_Z,1},\\
    \hat p_{\mathrm{anc}}'
    &=\hat p_{\mathrm{anc}}+\hat x_{\mathrm{in}}
      +\hat\Delta_{C_Z,2},\\
    \hat x_{\mathrm{in}}'
    &=\hat x_{\mathrm{in}}+\hat\Delta_{C_Z,3},\\
    \hat p_{\mathrm{in}}'
    &=\hat p_{\mathrm{in}}+\hat x_{\mathrm{anc}}
      +\hat\Delta_{C_Z,4}.
\end{align}
\end{subequations}
The ancilla momentum quadrature is measured, yielding an outcome $m$ associated with
\begin{align}
    \hat m\equiv\hat p_{\mathrm{anc}}'
    =\hat p_{\mathrm{anc}}+\hat x_{\mathrm{in}}
     +\hat\Delta_{C_Z,2}.
\end{align}
The rotations in the ideal circuit are absorbed into the ancilla preparation and the readout basis.
Consequently, the measurement outcome $m$ corresponds to the negative of the $x$-quadrature outcome in Appendix~\ref{App:CPG_ideal}, and the feedforward shear becomes $\hat P(3\gamma m)$.
We also apply the momentum displacement
$\hat D(0,-3\gamma m^2+d_{\mathrm{bias}})$,
where $d_{\mathrm{bias}}$ is a fixed bias-correction displacement to be determined below.

The shear macronode adds noise after the shear transformation.
For its output-port assignment, we use
\begin{align}
    \langle\hat\Delta_{P,1}^2\rangle
    &=2\sigma_{\mathrm{B},\mathrm{sq}}^2,
    &\langle\hat\Delta_{P,2}^2\rangle
    &=2\sigma_{\mathrm{A},\mathrm{sq}}^2.
\end{align}
The statistics of these noise terms are assumed to be independent of $m$.
The output quadratures are then
\begin{subequations}
\begin{align}
    \hat x_{\mathrm{out}}
    &=\hat x_{\mathrm{in}}'+\hat\Delta_{P,1},\\
    \hat p_{\mathrm{out}}
    &=\hat p_{\mathrm{in}}'
      +6\gamma\hat m\hat x_{\mathrm{in}}'
      -3\gamma\hat m^2
      +d_{\mathrm{bias}}+\hat\Delta_{P,2}.
\end{align}
\end{subequations}
Substituting the expressions above gives
\begin{subequations}
\label{eq:CPG_QRL_output}
\begin{align}
    \hat x_{\mathrm{out}}
    &=\hat x_{\mathrm{in}}
      +\underbrace{\hat\Delta_{C_Z,3}+\hat\Delta_{P,1}}
       _{\hat\Delta_{\mathrm{CPG},x}},\\
    \hat p_{\mathrm{out}}
    &=\hat p_{\mathrm{in}}+3\gamma\hat x_{\mathrm{in}}^2
      +\hat\Delta_{\mathrm{CPG},p}(\gamma,\hat x_{\mathrm{in}}),
\end{align}
\end{subequations}
where
\begin{align}
    \hat\Delta_{\mathrm{CPG},p}(\gamma,\hat x_{\mathrm{in}})
    &=\hat x_{\mathrm{anc}}-3\gamma\hat p_{\mathrm{anc}}^2 \nonumber\\
    &\quad +\hat\Delta_{C_Z,4}+\hat\Delta_{P,2}
      \nonumber\\
    &\quad+6\gamma\left(
        \hat x_{\mathrm{in}}+\hat p_{\mathrm{anc}}
        +\hat\Delta_{C_Z,2}
      \right)\hat\Delta_{C_Z,3}
      \nonumber\\
    &\quad-6\gamma\hat p_{\mathrm{anc}}\hat\Delta_{C_Z,2}
      -3\gamma\hat\Delta_{C_Z,2}^2 \nonumber\\
	&\quad +d_{\mathrm{bias}}.
\end{align}
The combination $\hat x_{\mathrm{anc}}-3\gamma\hat p_{\mathrm{anc}}^2$ represents the ancilla contribution.
It annihilates the ideal rotated CPS, $\hat R(-\pi/2)|\mathrm{CPS}\rangle$, but generally produces nonzero noise for a nonideal ancillary state.

For the zero-mean ancilla considered here, the output means are
\begin{subequations}
\label{eq:CPG_QRL_means}
\begin{align}
    \mu_{\mathrm{out},x}
    &=\mu_{\mathrm{in},x},\\
    \mu_{\mathrm{out},p}
    &=\mu_{\mathrm{in},p}
      +3\gamma\left(\mu_{\mathrm{in},x}^2
                     +\sigma_{\mathrm{in},x}^2\right)
      \nonumber\\
    &\quad-3\gamma\left(\sigma_{\mathrm{anc},p}^2
                         +2\sigma_{\mathrm{A},\mathrm{sq}}^2\right)
      +d_{\mathrm{bias}}.
\end{align}
\end{subequations}
The term $-6\gamma\sigma_{\mathrm{A},\mathrm{sq}}^2$ originates from the controlled-$Z$ noise in the measured ancillary quadrature, since
$\langle\hat\Delta_{C_Z,2}^2\rangle=2\sigma_{\mathrm{A},\mathrm{sq}}^2$.
We therefore choose
\begin{align}
    d_{\mathrm{bias}}
    =3\gamma\left(\sigma_{\mathrm{anc},p}^2
                   +2\sigma_{\mathrm{A},\mathrm{sq}}^2\right)
    \label{eq:CPG_bias}
\end{align}
to cancel both the ancilla-induced and the gate-noise-induced biases, giving
\begin{align}
    \langle\hat p_{\mathrm{out}}\rangle
    =\left\langle\hat p_{\mathrm{in}}
                  +3\gamma\hat x_{\mathrm{in}}^2\right\rangle, \quad
	\langle\hat\Delta_{\mathrm{CPG},p}(\gamma,\hat x_{\mathrm{in}})\rangle =0.
\end{align}

More generally, for an independent ancilla with nonzero means, the required displacement is
$-\mu_{\mathrm{anc},x}
+3\gamma(\mu_{\mathrm{anc},p}^2+\sigma_{\mathrm{anc},p}^2
+2\sigma_{\mathrm{A},\mathrm{sq}}^2)$.
This fixed displacement cancels the bias but does not remove the noise fluctuations or change the output covariance matrix.
The covariance expressions below assume the zero-mean Gaussian ancilla specified above.

For a general input state, the output covariance depends on higher-order quadrature moments~\cite{kala2026higher}.
We define
\begin{align}
    M_{i,j}\equiv\frac{1}{2}\left\langle
        \left\{(\hat x_{\mathrm{in}}-\mu_{\mathrm{in},x})^i,
        (\hat p_{\mathrm{in}}-\mu_{\mathrm{in},p})^j\right\}
    \right\rangle.
\end{align}
The moments needed here satisfy
\begin{subequations}
\label{eq:CPG_covariance_formula}
\begin{align}
    \operatorname{Cov}(\hat x_{\mathrm{in}},\hat x_{\mathrm{in}}^2)
    &=2\mu_{\mathrm{in},x}\sigma_{\mathrm{in},x}^2+M_{3,0},\\
    \operatorname{Cov}(\hat p_{\mathrm{in}},\hat x_{\mathrm{in}}^2)
    &=2\mu_{\mathrm{in},x}\sigma_{\mathrm{in},xp}+M_{2,1},\\
    \operatorname{Var}(\hat x_{\mathrm{in}}^2)
    &=4\mu_{\mathrm{in},x}^2\sigma_{\mathrm{in},x}^2
      +4\mu_{\mathrm{in},x}M_{3,0}
      \nonumber\\
    &\quad+M_{4,0}-\sigma_{\mathrm{in},x}^4.
\end{align}
\end{subequations}
Using these identities in Eq.~\eqref{eq:CPG_QRL_output}, we obtain
\begin{subequations}
\label{eq:CPG_QRL_covariance_general}
\begin{align}
	\nonumber
    \sigma_{\mathrm{out},x}^2
	&=\operatorname{Var}(\hat x_{\mathrm{in}}) + \operatorname{Var}(\hat\Delta_{\mathrm{CPG},x}) \\
    &=\sigma_{\mathrm{in},x}^2
      +2\sigma_{\mathrm{D},\mathrm{sq}}^2
      +2\sigma_{\mathrm{B},\mathrm{sq}}^2,\\
	\nonumber
    \sigma_{\mathrm{out},xp}
	&=\operatorname{Cov}(\hat x_{\mathrm{in}},\ \hat p_{\mathrm{in}}
	+3\gamma \hat x_{\mathrm{in}}^2) \\
	\nonumber
	& \quad
	+\operatorname{Cov}(\hat\Delta_{\mathrm{CPG},x}, \hat\Delta_{\mathrm{CPG},p}(\gamma,\hat x_{\mathrm{in}}))
	\\
    &=\sigma_{\mathrm{in},xp}
      +6\gamma\mu_{\mathrm{in},x}
       \left(\sigma_{\mathrm{in},x}^2
             +2\sigma_{\mathrm{D},\mathrm{sq}}^2\right)
      \nonumber\\
    &\quad+3\gamma M_{3,0},\\
	\nonumber
    \sigma_{\mathrm{out},p}^2
		&=\operatorname{Var}(\hat p_{\mathrm{in}} 
		+ 3\gamma \hat x_{\mathrm{in}}^2)
		+ \operatorname{Var}(\hat\Delta_{\mathrm{CPG},p}(\gamma,\hat x_{\mathrm{in}})) \\
    &=\sigma_{\mathrm{in},p}^2
      +6\gamma\left(2\mu_{\mathrm{in},x}\sigma_{\mathrm{in},xp}
                    +M_{2,1}\right)
      \nonumber\\
    &\quad+9\gamma^2\Bigl[
        4\mu_{\mathrm{in},x}^2\sigma_{\mathrm{in},x}^2
        +4\mu_{\mathrm{in},x}M_{3,0}
        \nonumber\\
    &\qquad\qquad+M_{4,0}-\sigma_{\mathrm{in},x}^4
      \Bigr]+\mathcal V_{\mathrm{noise}},
\end{align}
\end{subequations}
where
\begin{align}
    \mathcal V_{\mathrm{noise}}
	\nonumber
    &=\operatorname{Var}(\hat\Delta_{\mathrm{CPG},p}(\gamma,\hat x_{\mathrm{in}})) \\
	&=\sigma_{\mathrm{anc},x}^2
      +2\sigma_{\mathrm{C},\mathrm{sq}}^2
      +2\sigma_{\mathrm{A},\mathrm{sq}}^2
      \nonumber\\
    &\quad
	+18\gamma^2
      \left(\sigma_{\mathrm{anc},p}^2
             +2\sigma_{\mathrm{A},\mathrm{sq}}^2\right)^2
      \nonumber\\
    &	\hspace{-3em}
	\quad+72\gamma^2\sigma_{\mathrm{D},\mathrm{sq}}^2
      \Bigl(\mu_{\mathrm{in},x}^2+\sigma_{\mathrm{in},x}^2
	+\sigma_{\mathrm{anc},p}^2
      +2\sigma_{\mathrm{A},\mathrm{sq}}^2\Bigr).
    \label{eq:CPG_QRL_noise_variance}
\end{align}
The last term arises from
$6\gamma\hat m\hat\Delta_{C_Z,3}$ and depends on the input through
\begin{align}
    \langle\hat m^2\rangle
    =\mu_{\mathrm{in},x}^2+\sigma_{\mathrm{in},x}^2
      +\sigma_{\mathrm{anc},p}^2
      +2\sigma_{\mathrm{A},\mathrm{sq}}^2.
\end{align}
The same noise operator $\hat\Delta_{C_Z,3}$ contributes to
$\hat x_{\mathrm{out}}$, giving the additional covariance
\begin{align}
	\operatorname{Cov}(\hat\Delta_{\mathrm{CPG},x}, \hat\Delta_{\mathrm{CPG},p}(\gamma,\hat x_{\mathrm{in}})) = 12\gamma\mu_{\mathrm{in},x}\sigma_{\mathrm{D},\mathrm{sq}}^2
\end{align}
in $\sigma_{\mathrm{out},xp}$.

For a Gaussian input state, $M_{3,0}=M_{2,1}=0$ and $M_{4,0}=3\sigma_{\mathrm{in},x}^4$.
Equation~\eqref{eq:CPG_QRL_covariance_general} then reduces to
\begin{subequations}
\label{eq:CPG_QRL_covariance_Gaussian}
\begin{align}
    \sigma_{\mathrm{out},x}^2
    &=\sigma_{\mathrm{in},x}^2
      +2\sigma_{\mathrm{D},\mathrm{sq}}^2
      +2\sigma_{\mathrm{B},\mathrm{sq}}^2,\\
    \sigma_{\mathrm{out},xp}
    &=\sigma_{\mathrm{in},xp}
      +6\gamma\mu_{\mathrm{in},x}
       \left(\sigma_{\mathrm{in},x}^2
             +2\sigma_{\mathrm{D},\mathrm{sq}}^2\right),\\
    \sigma_{\mathrm{out},p}^2
    &=\sigma_{\mathrm{in},p}^2
      +12\gamma\mu_{\mathrm{in},x}\sigma_{\mathrm{in},xp}
      \nonumber\\
    &\quad+18\gamma^2\sigma_{\mathrm{in},x}^2
      \left(2\mu_{\mathrm{in},x}^2
             +\sigma_{\mathrm{in},x}^2\right)
      +\mathcal V_{\mathrm{noise}}.
\end{align}
\end{subequations}
The expressions in Eq.~\eqref{eq:CPG_QRL_covariance_Gaussian} are exact for a Gaussian input to an individual CPG circuit, but the output is generally non-Gaussian.
For concatenated CPGs with intervening rotations, the Gaussian moment identities cannot in general be reapplied to subsequent
stages. Therefore, the higher-order moments in Eq.~\eqref{eq:CPG_QRL_covariance_general} must be retained unless a Gaussian approximation is explicitly made.

\section{Symmetric decomposition of the nonlinear unitary operation}
\label{App:Sasaki_symmetric}

The first-order product formula for $\hat{U}_\text{NL}$ in
Eq.~\eqref{eq:UNL_xp_original} can be improved by using a symmetric
second-order Suzuki--Trotter decomposition.
Let $t'=t/N_\text{T}$ and $\gamma_{t'}=\tfrac{2\sqrt{2}}{3\sqrt{3}}t'$.
Using the rotated CPGs defined in the main text, we introduce
\begin{align}
 \hat{U}_{d}(t')
 &=\hat{C}_P\left(-\tfrac{\pi}{3},\tfrac{\gamma_{t'}}{2}\right)
   \hat{D}(\sqrt{2}t',0)
   \hat{C}_P\left(-\tfrac{2\pi}{3},\gamma_{t'}\right)
   \nonumber\\
 &\quad\times\hat{D}(\sqrt{2}t',0)
   \hat{C}_P\left(-\tfrac{\pi}{3},\tfrac{\gamma_{t'}}{2}\right).
 \label{eq:Sasaki_symmetric_step}
\end{align}

The linear term of this product is $t'\hat{K}$. 
Moreover, its symmetric ordering gives
$\hat{U}_d(-t')=\hat{U}_d(t')^{-1}$, so the formal BCH
expansion of $\log\hat{U}_d(t')$ contains only odd powers of
$t'$. Therefore,
\begin{align}
	 \log\hat{U}_d(t')
 		&=t'\hat{K}+\mathcal{O}(t'^3),
 \nonumber\\
 	N_\text{T} \log\hat{U}_d(t/N_\text{T})
		 &=t\hat{K}+\mathcal{O}\left(\tfrac{t^3}{N_\text{T}^2}\right),
 \label{eq:Sasaki_symmetric_BCH}
\end{align}
which yields, for fixed $t$ and sufficiently large $N_\text{T}$,
\begin{align}
	 \hat{U}_\text{NL}
 		=\left[\hat{U}_d(t/N_\text{T})\right]^{N_\text{T}}
  		 +\mathcal{O}\left(\tfrac{t^3}{N_\text{T}^2}\right).
  \label{eq:Sasaki_symmetric_N}
\end{align}
Thus, the error improves from $\mathcal{O}(t^2/N_\text{T})$ for the
first-order sequence to $\mathcal{O}(t^3/N_\text{T}^2)$.
These orders describe the ideal product formula on states for which
the relevant operator expansions are well defined.

Although Eq.~\eqref{eq:Sasaki_symmetric_step} contains three CPGs,
the adjacent CPGs at each boundary between successive steps combine as
\begin{align}
	 \hat{C}_P\left(-\tfrac{\pi}{3},\tfrac{\gamma_{t'}}{2}\right)^2
 	=\hat{C}_P\left(-\tfrac{\pi}{3},\gamma_{t'}\right).
\end{align}
Consequently, the $N_\text{T}$-step sequence requires only $2N_\text{T}+1$ CPGs,
compared with $2N_\text{T}$ for the first-order sequence. The improved error
scaling therefore costs only one additional CPG.

\section{Analysis of the two-CPG circuit}
\label{App:multiple_CPG}

\subsection{Output mean quadratures}
\label{App:multiple_CPG_means}

We derive the output quadrature means of the two-CPG circuit shown in Fig.~\ref{fig5}(d), which corresponds to a single Suzuki--Trotter step for the nonlinear unitary operation $\hat{U}_\text{NL}$ introduced in Sec.~\ref{sec:multipleCPG}.
We label the modes after the first rotation, first CPG, second rotation, and second CPG by i, ii, iii, and iv, respectively, as
\begin{align}
    &\xrightarrow{\mathrm{in}}\ \hat R(-\tfrac{2\pi}{3})
	\ \xrightarrow{\mathrm{i}}\
	\hat C_P (\gamma_1(t))
    \ \xrightarrow{\mathrm{ii}} \ 
	\hat R(\tfrac{\pi}{3})
    \nonumber\\
	% &\quad
	&
	\ \xrightarrow{\mathrm{iii}}\ 
	\hat C_P (\gamma_2(t))
	\ \xrightarrow{\mathrm{iv}}\ 
	\hat R(\tfrac{\pi}{3})
	\to 
	\hat D(2\sqrt{2}t,0)
	\ \xrightarrow{\mathrm{out}},
\end{align}
where
\begin{align}
	\gamma_1 (t) = \gamma_2 (t) = \frac{2\sqrt{2}}{3\sqrt{3}}t.
    \label{eq:Sasaki_t_definition}
\end{align}

We use the notation introduced in Appendix~\ref{App:CPG_QRL}.
We assume a Gaussian input state with arbitrary means and covariances.
No Gaussian approximation is made for the states after the first CPG.
For simplicity, we assume equal resource squeezing,
$2\sigma_{k,\mathrm{sq}}^2=2\sigma_{\mathrm{sq}}^2$
for $k=\mathrm{A},\mathrm{B},\mathrm{C},\mathrm{D}$.
The two CPG ancillae are independent, zero-mean Gaussian states initialized as described in Appendix~\ref{App:CPG_QRL}.
Their variances are given by Eq.~\eqref{eq:CPG_ancilla_initialization}; in particular, $\sigma_{\mathrm{anc},x}^2=2\sigma_{\mathrm{sq}}^2$.
Their bias corrections are chosen according to
Eq.~\eqref{eq:CPG_bias}, namely $d_{\mathrm{bias}}=\tfrac{2\sqrt{2}}{\sqrt{3}}t(\sigma_{\mathrm{anc},p}^2+2\sigma_{\mathrm{sq}}^2)$.
We represent the mean vector and covariance matrix of mode $j$ as
\begin{align}
    \boldsymbol\mu_j&=
    \begin{pmatrix}\mu_{j,x}\\\mu_{j,p}\end{pmatrix},
    &\boldsymbol V_j&=
    \begin{pmatrix}
        \sigma_{j,x}^2&\sigma_{j,xp}\\
        \sigma_{j,xp}&\sigma_{j,p}^2
    \end{pmatrix}.
\end{align}

A rotation $\hat R (\psi)$ implemented on the QRL transforms the mean vector and covariance matrix as
\begin{align}
	\label{eq:Sasaki_rot_mean}
    \boldsymbol\mu_{j'} &=\boldsymbol{R}(\psi)\boldsymbol\mu_{j},
    \\
    \boldsymbol{V}_{j'}&=\boldsymbol{R}(\psi)\boldsymbol{V}_{j}\boldsymbol{R}(\psi)^{\mathrm T}
        +2 \sigma_{\mathrm{sq}}^2 \boldsymbol{I}_2,
	\label{eq:Sasaki_rot_var}
\end{align}
where $\boldsymbol{R}(\psi )=\bigl(\begin{smallmatrix}
\cos\psi&-\sin\psi\\\sin\psi&\cos\psi
\end{smallmatrix}\bigr)$ is the quadrature rotation matrix and $\boldsymbol{I}_2$ is the $2\times2$ identity matrix.
Each CPG adds a mean displacement to the $p$ quadrature:
\begin{align}
	\label{eq:Sasaki_cpg_mean}
    \boldsymbol\mu_{\mathrm{ii}} &= \boldsymbol\mu_{\mathrm{i}} + \begin{pmatrix} 0 \\ \mu_{\mathrm{CPG,1}} \end{pmatrix}, 
	&
    \boldsymbol\mu_{\mathrm{iv}} &= \boldsymbol\mu_{\mathrm{iii}} + \begin{pmatrix} 0 \\ \mu_{\mathrm{CPG,2}} \end{pmatrix},
\end{align}
where
\begin{align}
\mu_{\mathrm{CPG,1}} & = 3\gamma_1 (t) \mathcal{M}_1,
& \mu_{\mathrm{CPG,2}} & = 3\gamma_2 (t) \mathcal{M}_2 (t),
\end{align}
and 
\begin{align}
	\mathcal{M}_1 & = \left \langle \hat x_{\mathrm{i}}^2\right \rangle = \mu_{\mathrm{i},x}^2 + \sigma_{\mathrm{i},x}^2\\
	&= \frac{1}{4}\Big[ \left(\mu_{\mathrm{in},x} - \sqrt{3}\mu_{\mathrm{in},p} \right)^2
	\nonumber \displaybreak[1] \\
	& \qquad + \sigma_{\mathrm{in},x}^2 + 3 \sigma_{\mathrm{in},p}^2 - 2\sqrt{3} \sigma_{\mathrm{in},xp} \Big]
	+ 2 \sigma_{\mathrm{sq}}^2,
\label{eq:Sasaki_momment1} \displaybreak[1]\\
	\mathcal{M}_2 (t)& = \left \langle \hat x_{\mathrm{iii}}^2\right \rangle = \mu_{\mathrm{iii},x}^2 + \sigma_{\mathrm{iii},x}^2 \displaybreak[1]\\
	\nonumber
	& = \frac{1}{2}\left( 
		\mu_{\mathrm{in},x}^2 + 3\mu_{\mathrm{in},p}^2
		+ \sigma_{\mathrm{in},x}^2 + 3\sigma_{\mathrm{in},p}^2		
	\right) \\
	\nonumber
	&\quad -\mathcal{M}_1 + \frac{9}{4}\mu_{\mathrm{CPG},1}^2 \\
	\nonumber
	&\quad -\frac{\sqrt{3}}{2}\left( \mu_{\mathrm{in},x} + \sqrt{3} \mu_{\mathrm{in},p} \right) \mu_{\mathrm{CPG},1} \\
	\nonumber
	&\quad + \frac{3\sqrt{3}}{4} \gamma_1 \left( -\mu_{\mathrm{in},x} + \sqrt{3} \mu_{\mathrm{in},p} \right)
	\left( \sigma_{\mathrm{in},x}^2 - 3\sigma_{\mathrm{in},p}^2\right) \\
	&\quad -\frac{27}{32}\gamma_1^2  \left(-\mu_{\mathrm{in},x} + \sqrt{3} \mu_{\mathrm{in},p}\right) ^4 + \mathcal{N},
\label{eq:Sasaki_momment2} \displaybreak[1]\\
	\nonumber
	\mathcal{N} & = \frac{1}{4}\big[
		\operatorname{Var}(\hat\Delta_{\mathrm{CPG},x})
		+ 3\operatorname{Var}(\hat\Delta_{\mathrm{CPG},p}(\gamma_1,\hat x_{\mathrm{i}})) \\
		& \quad 
		-2\sqrt{3} \operatorname{Cov}(\hat\Delta_{\mathrm{CPG},x}, \hat\Delta_{\mathrm{CPG},p}(\gamma_1,\hat x_{\mathrm{i}}))
		\big]  
		\nonumber\\
		& \quad 
		+ \big[ 6 + 3\sqrt{3} \gamma_1 (\mu_{\mathrm{in},x} - \sqrt{3} \mu_{\mathrm{in},p} ) 
		\big]\sigma_{\mathrm{sq}}^2 .
\label{eq:Sasaki_noise_general}
\end{align}
For a fixed input state and fixed noise statistics, $\mathcal M_1$ is independent of $t$, whereas $\mathcal M_2(t)$ is a polynomial in $t$ of degree at most two.
Its linear term vanishes for zero-mean inputs.
We use this property in the fitting model introduced in Appendix~\ref{App:Sasaki_fit}.
The term $\mathcal N$ collects contributions from the finite ancillary and resource variances, including those arising from the first rotation.
It depends on the input moments and on $\gamma_1$.
To derive Eqs.~\eqref{eq:Sasaki_momment1} and~\eqref{eq:Sasaki_momment2}, we use
Eqs.~\eqref{eq:CPG_covariance_formula}, \eqref{eq:CPG_QRL_covariance_general}, \eqref{eq:Sasaki_rot_mean}, \eqref{eq:Sasaki_rot_var}, and~\eqref{eq:Sasaki_cpg_mean}.
The required intermediate moments are
\begingroup
\allowdisplaybreaks[2]
\begin{align}
	\mu_{\mathrm{i},x} &= \frac{1}{2}\left(- \mu_{\mathrm{in},x} + \sqrt{3}\mu_{\mathrm{in},p} \right), \\
	\mu_{\mathrm{i},p} &= - \frac{1}{2}\left(\sqrt{3} \mu_{\mathrm{in},x} + \mu_{\mathrm{in},p} \right), \\
	\mu_{\mathrm{iii},x} &= \frac{1}{2}\left(
		\mu_{\mathrm{in},x} + \sqrt{3} \mu_{\mathrm{in},p} - \sqrt{3} \mu_{\mathrm{CPG},1}
	\right), \\
	\sigma_{\mathrm{i},x}^2 & = \frac{1}{4} \left( 
		\sigma_{\mathrm{in},x}^2 + 3 \sigma_{\mathrm{in},p}^2 - 2\sqrt{3} \sigma_{\mathrm{in},xp}
	\right) + 2\sigma_{\mathrm{sq}}^2, \\
	\sigma_{\mathrm{i},p}^2 & = \frac{1}{4} \left( 
		3 \sigma_{\mathrm{in},x}^2 +  \sigma_{\mathrm{in},p}^2 + 2\sqrt{3} \sigma_{\mathrm{in},xp}
	\right) + 2\sigma_{\mathrm{sq}}^2, \\
	\sigma_{\mathrm{i},xp} & = \frac{1}{4} \left( 
		\sqrt{3} \sigma_{\mathrm{in},x}^2  - \sqrt{3}  \sigma_{\mathrm{in},p}^2 - 2 \sigma_{\mathrm{in},xp} 
	\right), \\
	\sigma_{\mathrm{ii},x}^2 & = \sigma_{\mathrm{i},x}^2
	+ \operatorname{Var}(\hat\Delta_{\mathrm{CPG},x}), \\
	\sigma_{\mathrm{ii},p}^2 
		& = \operatorname{Var}( \hat p_{\mathrm{i}} + 3\gamma_1 \hat x_{\mathrm{i}}^2) + 
		\operatorname{Var}(\hat\Delta_{\mathrm{CPG},p}(\gamma_1,\hat x_{\mathrm{i}})) \nonumber \\*
		& = 	
		\sigma_{\mathrm{i},p}^2
		+ \underbrace{2\mu_{\mathrm{CPG},1}^2 - 18\gamma_1^2 \mu_{\mathrm{i},x}^4}_{\operatorname{Var}(3\gamma_1 \hat x_{\mathrm{i}}^2)} + \underbrace{12\gamma_1 \mu_{\mathrm{i},x} \sigma_{\mathrm{i},xp}}_{2\operatorname{Cov}(\hat p_{\mathrm{i}}, \ 3\gamma_1 \hat x_{\mathrm{i}}^2)} \nonumber \\*
	 	&\quad + \operatorname{Var}(\hat\Delta_{\mathrm{CPG},p}(\gamma_1,\hat x_{\mathrm{i}})), \\
		\sigma_{\mathrm{ii},xp} & = \operatorname{Cov}(\hat x_{\mathrm{i}},\ \hat p_{\mathrm{i}} + 3\gamma_1 \hat x_{\mathrm{i}}^2) \nonumber \\*
		& \quad + \operatorname{Cov}(\hat\Delta_{\mathrm{CPG},x}, \hat\Delta_{\mathrm{CPG},p}(\gamma_1,\hat x_{\mathrm{i}})) \nonumber \\*
	 & = \sigma_{\mathrm{i},xp}
	 + \underbrace{6\gamma_1 \mu_{\mathrm{i},x} \sigma_{\mathrm{i},x}^2}_{\operatorname{Cov}(\hat x_{\mathrm{i}}, 3\gamma_1 \hat x_{\mathrm{i}}^2)}  \nonumber \\*
	 & \quad + \operatorname{Cov}(\hat\Delta_{\mathrm{CPG},x}, \hat\Delta_{\mathrm{CPG},p}(\gamma_1,\hat x_{\mathrm{i}})),\\
	\sigma_{\mathrm{iii},x}^2 & = \frac{1}{4} \left( \sigma_{\mathrm{ii},x}^2 + 3 \sigma_{\mathrm{ii},p}^2 - 2\sqrt{3} \sigma_{\mathrm{ii},xp} 
	\right)+ 2 \sigma_{\mathrm{sq}}^2.
\end{align}
\endgroup
The noise variances and covariance are explicitly given by
\begin{align}
	& \operatorname{Var}(\hat\Delta_{\mathrm{CPG},x})
	= 4\sigma_{\mathrm{sq}}^2,
	\\
	& \operatorname{Var}(\hat\Delta_{\mathrm{CPG},p}(\gamma_1,\hat x_{\mathrm{i}}))
	= \sigma_{\mathrm{anc},x}^2
	 + 4\sigma_{\mathrm{sq}}^2 
	 \nonumber \\
	 & \qquad + 18\gamma_1^2 
	       \left(\sigma_{\mathrm{anc},p}^2
             +2\sigma_{\mathrm{sq}}^2\right)^2
	+24\gamma_1 \mu_{\mathrm{CPG},1} \sigma_{\mathrm{sq}}^2
	\nonumber \\
	 & \qquad + 72 \gamma_1 ^2 \sigma_\mathrm{sq}^2 \left(
		\sigma_{\mathrm{anc},p}^2+2\sigma_\mathrm{sq}^2
	\right),
\label{eq:Sasaki_noise_for_fitting}
	\\
	& \operatorname{Cov}(\hat\Delta_{\mathrm{CPG},x}, \hat\Delta_{\mathrm{CPG},p}(\gamma_1,\hat x_{\mathrm{i}}))
	= 12\gamma_1 \mu_{\mathrm{i},x} \sigma_{\mathrm{sq}}^2.
\end{align}
We also use the identity
\begin{align}
	& \frac{1}{4} \big[ (\mu_{\mathrm{i},x} - \sqrt{3}\mu_{\mathrm{i},p})^2
		+ \sigma_{\mathrm{i},x}^2 + 3 \sigma_{\mathrm{i},p}^2 -2\sqrt{3} \sigma_{\mathrm{i},xp} \big]
	\nonumber \\
	& 
		= 
		\frac{1}{4} \big[(\mu_{\mathrm{in},x} + \sqrt{3}\mu_{\mathrm{in},p})^2
		+ \sigma_{\mathrm{in},x}^2 + 3 \sigma_{\mathrm{in},p}^2 +2\sqrt{3} \sigma_{\mathrm{in},xp} \big] \nonumber \\
	& \quad		+ 2 \sigma_{\mathrm{sq}}^2
	\nonumber \\
	& 
		= - \mathcal{M}_1
		+ \frac{1}{2}
			(\mu_{\mathrm{in},x}^2 + 3 \mu_{\mathrm{in},p}^2
		+ \sigma_{\mathrm{in},x}^2 + 3 \sigma_{\mathrm{in},p}^2)
		+ 4 \sigma_{\mathrm{sq}}^2.
\end{align}
Note that $\mathcal{N}$ contains the $18\gamma_1  \sigma^2_{\mathrm{sq}}\mu_{\mathrm{CPG},1}$ term depending on the CPG quadratic displacement.

Using Eq.~\eqref{eq:Sasaki_rot_mean} and Eq.~\eqref{eq:Sasaki_cpg_mean}, the output mean vector is calculated as
\begin{align}
	\boldsymbol{\mu}_{\mathrm{out}} &=
	\begin{pmatrix}
		2\sqrt{2}t \\ 0
	\end{pmatrix}
	+
	\boldsymbol{R}(\tfrac{\pi}{3})
	\Bigg[
		\begin{pmatrix} 0 \\ \mu_{\mathrm{CPG,2}} \end{pmatrix}
		\nonumber \\
	&\qquad
	+
	\boldsymbol{R}(\tfrac{\pi}{3})
	\bigg\{
		\begin{pmatrix} 0 \\ \mu_{\mathrm{CPG,1}} \end{pmatrix}
		+
		\boldsymbol{R}(-\tfrac{2\pi}{3})
		\boldsymbol{\mu}_{\mathrm{in}}		
	\bigg\}
		\Bigg]
	\nonumber \\
	& = 
	\boldsymbol{\mu}_{\mathrm{in}}
	+ 
	\begin{pmatrix}
		2\sqrt{2}t - \frac{\sqrt{3}}{2}\left( 
			\mu_{\mathrm{CPG,2}} + \mu_{\mathrm{CPG,1}}
		\right) \\
		\frac{1}{2}\left( 
			\mu_{\mathrm{CPG,2}} - \mu_{\mathrm{CPG,1}}
		\right) 
	\end{pmatrix}.
\label{eq:Sasaki_output_mean}
\end{align}
Using
\begin{align}
	\mu_{\mathrm{CPG,2}} & = 
	3 \gamma_2(t) \mathcal{M}_2 (t=0) +\mathcal{O}(t^2), \\
	\mathcal{M}_2 (t=0) 
	&= \frac{1}{4}\Big[ \left(\mu_{\mathrm{in},x} + \sqrt{3}\mu_{\mathrm{in},p} \right)^2
	\nonumber \\
	% & \qquad 
	& \hspace{-2em} + \sigma_{\mathrm{in},x}^2 + 3 \sigma_{\mathrm{in},p}^2 + 2\sqrt{3} \sigma_{\mathrm{in},xp} \Big]
	+ \frac{19}{2} \sigma_{\mathrm{sq}}^2,
\end{align}
the output means to first order in $t$ are
\begin{align}
	\mu_{\mathrm{out},x} &=
	\mu_{\mathrm{in},x} 
		+2\sqrt{2}t \big[
			1 - 
			\tfrac{1}{4} (
				\mu_{\mathrm{in},x}^2 + 3 \mu_{\mathrm{in},p}^2
		\nonumber \\
		& \qquad
				+\sigma_{\mathrm{in},x}^2 + 3 \sigma_{\mathrm{in},p}^2
			)
		\big] 
		-\tfrac{23\sqrt{2}}{2}t\sigma_{\mathrm{sq}}^2
		+\mathcal{O}(t^2), \\
	\mu_{\mathrm{out},p} &=
	\mu_{\mathrm{in},p}
		+\sqrt{2}t(
			\mu_{\mathrm{in},x}\mu_{\mathrm{in},p}
			+\sigma_{\mathrm{in},xp}
		) 
		\nonumber \\
		& \qquad
		+\tfrac{5\sqrt{6}}{2}t \sigma_{\mathrm{sq}}^2
		+\mathcal{O}(t^2).
\end{align}
For $\sigma_{\mathrm{sq}}^2=0$, these expressions reduce to the first-order mean transformations of the ideal nonlinear unitary operation $\hat{U}_\text{NL}$ given in Eq.~\eqref{eq:UNL_x_HeisenbergPic} and Eq.~\eqref{eq:UNL_p_HeisenbergPic}.

\subsection{Estimation of the interaction parameter}
\label{App:Sasaki_fit}

We estimate the effective interaction parameter $t$ from the output quadrature means measured while scanning the input initialization angle $\theta$.
Our fitting model parameterizes the mean displacement generated by the first
CPG, uses this displacement to calculate the response of the second CPG,
and then applies the final rotation and displacement to obtain the output
means. Throughout this subsection, the physical input states are assumed to
be zero-mean Gaussian states.

For an ideally rotated squeezed Gaussian input, the moments are
\begin{subequations}
\label{eq:Sasaki_ideal_input_scan}
\begin{align}
    \boldsymbol\mu_{\mathrm{in}} &= \boldsymbol 0,\\
    \sigma_{\mathrm{in},x}^{2}(\theta)
    &= \sigma_+^{2}+\sigma_-^{2}\cos 2\theta,\\
    \sigma_{\mathrm{in},p}^{2}(\theta)
    &= \sigma_+^{2}-\sigma_-^{2}\cos 2\theta,\\
    \sigma_{\mathrm{in},xp}(\theta)
    &= \sigma_-^{2}\sin 2\theta,
\end{align}
\end{subequations}
where
$\sigma_\pm^{2}\equiv
(\sigma_{\mathrm{in},\mathrm{asq}}^{2}
\pm\sigma_{\mathrm{in},\mathrm{sq}}^{2})/2$.
Here, $\theta=0$ corresponds to a $p$-squeezed input.
Equation~\eqref{eq:Sasaki_momment1} therefore implies that the mean
$p$-displacement generated by the first CPG contains only a constant term
and second harmonics of $\theta$ in the ideal case.
We parameterize this displacement as
\begin{subequations}
\label{eq:Sasaki_mu1_fit}
\begin{align}
    \mu_{\mathrm{CPG},1}(\theta;t)
    &=tF_{\mathrm{fit}}(\theta),\\
    F_{\mathrm{fit}}(\theta)
    &=a_0+\sum_{k=1}^{2}
    \left[
    a_{2kc}\cos(2k\theta)+a_{2ks}\sin(2k\theta)
    \right].
\end{align}
\end{subequations}
The fourth-harmonic terms allow for deviations of the angular dependence
from ideal state preparation. This extension does not relax the assumption
that the input at each angle is Gaussian.

To calibrate the variance-dependent contribution to the fitting model,
we acquire a reference scan with $t=0$ using the same circuit and input
preparation. From the measured output variances, we define
\begin{align}
    V_{\mathrm{ref}}(\theta)
    &\equiv
    \left.
    \left[
    \sigma_{\mathrm{out},x}^{2}(\theta)
    +3\sigma_{\mathrm{out},p}^{2}(\theta)
    \right]\right|_{t=0}.
    \label{eq:Sasaki_reference_variance}
\end{align}
Under the noise assumptions stated above, this quantity differs from
$\sigma_{\mathrm{in},x}^{2}(\theta)
+3\sigma_{\mathrm{in},p}^{2}(\theta)$ only by an angle-independent
contribution. Its effect on the output means is absorbed into the
parameter $\nu_0$ introduced below.
To obtain a smooth calibration function, we fit the two reference
variance curves separately using the five basis functions
$1$, $\cos2\theta$, $\sin2\theta$, $\cos4\theta$, and $\sin4\theta$.
In the following, $V_{\mathrm{ref}}(\theta)$ denotes the combination
of these fitted curves, which is held fixed during each subsequent
fit of the nonzero-$t$ mean data.

The same reference scan also provides an empirical baseline for the
output means. At each sampled angle, we subtract the reference means
from the corresponding nonzero-$t$ data to reduce angle-dependent
offsets that may arise from experimental imperfections, such as
imperfect phase control.

Using this reference calibration, we express the mean displacement
generated by the second CPG for zero-mean inputs [Eq.~\eqref{eq:Sasaki_momment2}] as
\begin{align}
    \mu_{\mathrm{CPG},2}(\theta;t)
    &={\sqrt{\frac{2}{3}}}\,tV_{\mathrm{ref}}(\theta)
    \nonumber\\
    &\quad+\frac{9}{2}\sqrt{\frac{2}{3}}\,
    t\mu_{\mathrm{CPG},1}(\theta;t)^2
    \nonumber\\
    &\quad+(\nu_1-1)\mu_{\mathrm{CPG},1}(\theta;t)+\nu_0.
    \label{eq:Sasaki_mu2_fit}
\end{align}
The parameters $\nu_1$ and $\nu_0$ are independent of $\theta$
but are fitted separately for each nonzero interaction setting.
The parameter $\nu_1$ accounts for the contribution proportional to
$\mu_{\mathrm{CPG},1}$ in $\mathcal N$
[see Eq.~\eqref{eq:Sasaki_noise_for_fitting}], whereas $\nu_0$ accounts
for the angle-independent contributions, including the offset introduced
by the reference variance calibration.
Although both parameters generally depend on the interaction strength,
we do not constrain their dependence on $t$ across the different data sets.

Substituting Eqs.~\eqref{eq:Sasaki_mu1_fit}
and~\eqref{eq:Sasaki_mu2_fit} into
Eq.~\eqref{eq:Sasaki_output_mean} gives the fitting functions for the output means:
\begin{subequations}
\label{eq:Sasaki_output_fit}
\begin{align}
    \mu_{\mathrm{fit},x}(\theta)
    &=2\sqrt2\,t-\frac{t}{\sqrt2}V_{\mathrm{ref}}(\theta)
    -\frac{9\sqrt2}{4}t^3F_{\mathrm{fit}}(\theta)^2
    \nonumber\\
    &\quad-\frac{\sqrt3}{2}\nu_1tF_{\mathrm{fit}}(\theta)
    -\frac{\sqrt3}{2}\nu_0,\\
    \mu_{\mathrm{fit},p}(\theta)
    &=\frac{t}{\sqrt6}V_{\mathrm{ref}}(\theta)
    +\frac94\sqrt{\frac23}\,t^3F_{\mathrm{fit}}(\theta)^2
    \nonumber\\
    &\quad+\frac12(\nu_1-2)tF_{\mathrm{fit}}(\theta)
    +\frac12\nu_0.
\end{align}
\end{subequations}
The terms proportional to $t^3F_{\mathrm{fit}}(\theta)^2$ retain the
higher-order response generated by the two successive CPGs.
All harmonics generated by squaring $F_{\mathrm{fit}}$ are retained.

For each nonzero interaction setting, we simultaneously fit the baseline-subtracted output means of the $x$ and $p$ quadratures by minimizing the mean squared error between the measured data and the fitting model.
The eight fitting parameters are $t$, $a_0$, $a_{2c}$, $a_{2s}$, $a_{4c}$, $a_{4s}$, $\nu_0$, and $\nu_1$.
Table~\ref{tab:Sasaki_fit_parameters} lists the parameter values obtained by fitting the quadrature means averaged over all 100,000 measurements at each input angle.

\begin{table}[t]
    \centering
    \caption{
		Fitted parameters for each applied interaction parameter $t$.
        The uncertainties indicate standard errors.
    }
    \label{tab:Sasaki_fit_parameters}
    \resizebox{\columnwidth}{!}{%
    \begin{tabular}{l
        *{4}{
            S[table-format=-1.4]
            @{$\,\pm\,$}
            S[table-format=1.4]
        }
    }
        \toprule
        & \multicolumn{2}{c}{$-0.06$}
        & \multicolumn{2}{c}{$-0.10$}
        & \multicolumn{2}{c}{$-0.20$}
        & \multicolumn{2}{c}{$-0.30$} \\
        \midrule
        $t$
        & -0.060 & 0.001
        & -0.099 & 0.001
        & -0.201 & 0.001
        & -0.303 & 0.002 \\
        $a_0$
        & 2.6 & 0.3
        & 2.6 & 0.2
        & 2.55 & 0.08
        & 2.56 & 0.06 \\
        $a_{2c}$
        & -0.95 & 0.01
        & -0.940 & 0.009
        & -0.932 & 0.002
        & -0.929 & 0.009 \\
        $a_{2s}$
        & -1.02 & 0.03
        & -1.03 & 0.01
        & -1.010 & 0.009
        & -1.008 & 0.008 \\
        $a_{4c}$
        & 0.083 & 0.007
        & 0.080 & 0.007
        & 0.081 & 0.005
        & 0.087 & 0.004 \\
        $a_{4s}$
        & 0.10 & 0.01
        & 0.109 & 0.009
        & 0.121 & 0.005
        & 0.124 & 0.003 \\
        $\nu_0$
        & 0.354 & 0.009
        & 0.56 & 0.01
        & 0.89 & 0.02
        & 0.75 & 0.02 \\
        $\nu_1$
        & 0.01 & 0.02
        & 0.01 & 0.02
        & 0.03 & 0.03
        & 0.10 & 0.04 \\
        \bottomrule
    \end{tabular}
    }
\end{table}

\section{Proposed optical setup for non-Gaussian ancilla injection and input-output coupling}
\label{App:SetupForTwoPorts}

\begin{figure}[h]
	\centering
	\includegraphics[scale=1.0]{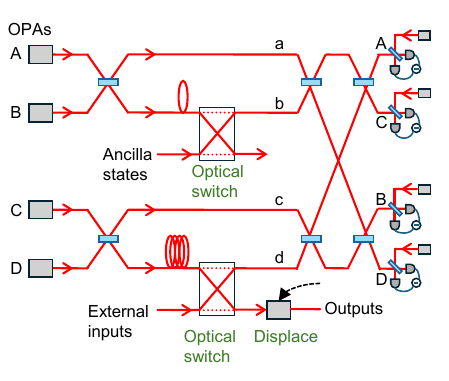}
	\caption{Proposed optical setup incorporating two optical switches for non-Gaussian ancilla state injection and external input-output coupling.}
	\label{fig7}
\end{figure}

In this appendix, we propose an optical setup designed to enable non-Gaussian state injection as well as external input-output coupling within the QRL architecture, as shown in Fig.~\ref{fig7}. In this configuration, two optical switches are introduced in modes b and d following the optical delay lines. These switches are designed to operate at the processor clock frequency (currently 100~MHz) and are synchronized with the optical wavepacket timing. In Fig.~\ref{fig7}, mode b is designated as the ancilla port while mode d serves as the external input-output port. An additional real-time displacement operation on the output port is required to complete the operation. For protocols such as the nonlinear unitary operation for binary coherent state discrimination, a photon detector can be placed at the output port to perform the final readout.

\section{Analysis of required QRL nullifier level and ancilla nonlinear squeezing to surpass the Gaussian limit in CPG}
\label{App:NLS}

\subsection{Nonlinear squeezing and the Gaussian limit}
\label{App:NLSQ_definition}

We assess the quantum non-Gaussianity of the CPG output using the nonlinear-quadrature variance~\cite{kala2022cubic},
\begin{align}
 \sigma^2_{\mathrm{NL}}(\gamma)
 &=\operatorname{Var}(\hat p-3\gamma\hat x^2),
 \label{eq:NLSQ_definition}
\end{align}
which measures the residual fluctuations after subtracting the
intended nonlinear transformation.
For $\gamma\neq0$, we express the cubic nonlinear squeezing (NLSQ) as
\begin{align}
	10\log_{10}\left[\frac{\sigma^2_{\mathrm{NL}}(\gamma)}{\sigma^2_{\mathrm{G}}(\gamma)}\right]\  (\mathrm{dB}),
\end{align}
where $\sigma^2_{\mathrm{G}}(\gamma) = \tfrac{3}{4}(18\gamma^2)^{1/3}$ is the minimum of $ \sigma^2_{\mathrm{NL}}(\gamma)$ over all Gaussian states and also bounds their mixtures~\cite{kala2022cubic}, called the Gaussian limit.
It is attained by a suitably squeezed pure Gaussian state, whose optimal squeezing depends on $|\gamma|$.
Note that  negative values of NLSQ certify quantum non-Gaussianity.

\subsection{Output nonlinear squeezing on the QRL}
\label{App:NLSQ_output}

We retain the notation, independence assumptions, and Gaussian gate-noise model of Appendix~\ref{App:CPG_QRL}, while allowing the ancilla to be non-Gaussian.
For simplicity, we assume equal resource squeezing $\sigma_{k,\mathrm{sq}}^2=\sigma_{\mathrm{sq}}^2$ for $k=\mathrm{A}, \mathrm{B}, \mathrm{C}, \mathrm{D}$.
The resource squeezing quoted below is $10\log_{10}(\sigma_{\mathrm{sq}}^2/\sigma_{\mathrm{vac}}^2)$~dB, with vacuum variance $\sigma_{\mathrm{vac}}^2=1/2$.

We denote the nonlinear quadrature variance of the rotated ancilla as
\begin{equation}
 \sigma^2_{\mathrm{anc},\mathrm{NL}}
 =\operatorname{Var}(\hat x_{\mathrm{anc}}-3\gamma\hat p_{\mathrm{anc}}^2).
 \label{eq:NLSQ_ancilla}
\end{equation}
The same Gaussian limit applies to this rotated nonlinear quadrature.
The operator relations in Eq.~\eqref{eq:CPG_QRL_output} remain valid for a non-Gaussian ancilla.
Combining the two output quadratures gives
\begin{align}
 &\hat p_{\mathrm{out}}-3\gamma\hat x_{\mathrm{out}}^2
   \nonumber\\ 
 &=\hat p_{\mathrm{in}}
   +\hat x_{\mathrm{anc}}-3\gamma\hat p_{\mathrm{anc}}^2
   +\hat\Delta_{C_Z,4}+\hat\Delta_{P,2}+d_{\mathrm{bias}}
   \nonumber\\
 &\quad+6\gamma\hat p_{\mathrm{anc}}
          (\hat\Delta_{C_Z,3}-\hat\Delta_{C_Z,2})
   \nonumber\\
 &\quad-3\gamma(\hat\Delta_{C_Z,3}-\hat\Delta_{C_Z,2})^2
   \nonumber\\
 &\quad-6\gamma(\hat x_{\mathrm{in}}+\hat\Delta_{C_Z,3})
          \hat\Delta_{P,1}-3\gamma\hat\Delta_{P,1}^2.
 \label{eq:NLSQ_output_operator}
\end{align}
The input term $3\gamma\hat x_{\mathrm{in}}^2$ cancels, while products
of quadratures and gate noise remain.
Using the independence and Gaussian moments of the gate noises, we obtain
\begin{align}
 \sigma^2_{\mathrm{out},\mathrm{NL}}
 &\equiv\operatorname{Var}(\hat p_{\mathrm{out}}
                         -3\gamma\hat x_{\mathrm{out}}^2)
   \nonumber\\
 &=\sigma_{\mathrm{in},p}^2+\sigma^2_{\mathrm{anc},\mathrm{NL}}
   +4\sigma_{\mathrm{sq}}^2+504\gamma^2\sigma_{\mathrm{sq}}^4
   \nonumber\\
 &\quad+72\gamma^2\sigma_{\mathrm{sq}}^2
 \Bigl[\sigma_{\mathrm{in},x}^2+\mu_{\mathrm{in},x}^2
   \nonumber\\
 &\hspace{8em}+2\bigl(\sigma_{\mathrm{anc},p}^2
                  +\mu_{\mathrm{anc},p}^2\bigr)\Bigr].
 \label{eq:NLSQ_output_general}
\end{align}
The term $4\sigma_{\mathrm{sq}}^2$ is the directly added momentum noise, $\operatorname{Var}(\hat\Delta_{C_Z,4}+\hat\Delta_{P,2})$.
The terms proportional to $72\gamma^2\sigma_{\mathrm{sq}}^2$ arise from
products of gate noise with the input $\operatorname{Var}(6\gamma \hat x_{\mathrm{in}} \hat\Delta_{P,1})$ or ancillary quadratures $\operatorname{Var}[6\gamma  \hat p_{\mathrm{anc}} (\hat\Delta_{C_Z,3}-\hat\Delta_{C_Z,2})]$, and $504\gamma^2\sigma_{\mathrm{sq}}^4$ collects the contributions quadratic in gate noise,
$\operatorname{Var}[3\gamma(\hat\Delta_{C_Z,3}-\hat\Delta_{C_Z,2})^2]+
\operatorname{Var}(6\gamma \hat\Delta_{C_Z,3}\hat\Delta_{P,1})+
\operatorname{Var}(3\gamma \hat\Delta_{P,1}^2)$.
The fixed bias displacement does not affect the variance.

Equation~\eqref{eq:NLSQ_output_general} requires no Gaussian assumption for the input or ancilla and retains the input moments explicitly.
Thus, it also covers QRL initialization by inserting Eq.~\eqref{eq:CPG_input_initialization}.
For the optimization below, we instead allow a pure input to be supplied independently at the controlled-$Z$ gate as shown in Appendix~\ref{App:SetupForTwoPorts}.

\subsection{Optimal output nonlinear squeezing}
\label{App:NLSQ_optimal}

We set $\mu_{\mathrm{in},x}=\mu_{\mathrm{anc},p}=0$
and assume a pure Gaussian input state squeezed along the quadrature axes, so that
$\sigma_{\mathrm{in},x}^2\sigma_{\mathrm{in},p}^2=1/4$.
Since $[\hat x_{\mathrm{anc}}-3\gamma\hat p_{\mathrm{anc}}^2,\ \hat p_{\mathrm{anc}}]=i$, the ancillary nonlinear-quadrature noise and momentum variance cannot be reduced independently,
\begin{equation}
 \sigma^2_{\mathrm{anc},\mathrm{NL}}\, \sigma_{\mathrm{anc},p}^2\ge\frac14.
 \label{eq:NLSQ_uncertainty}
\end{equation}
This inequality supplies a lower bound on $\sigma_{\mathrm{anc},p}^2$ for a specified $\sigma^2_{\mathrm{anc},\mathrm{NL}}$.
Equality is attained by applying $e^{-i\gamma\hat p_{\mathrm{anc}}^3}$ to a pure squeezed state with zero $\sigma_{xp}$.
Substituting $\sigma_{\mathrm{anc},p}^2=1/(4\sigma^2_{\mathrm{anc},\mathrm{NL}})$ and
$\sigma_{\mathrm{in},x}^2=1/(4\sigma_{\mathrm{in},p}^2)$ into Eq.~\eqref{eq:NLSQ_output_general} gives
\begin{align}
 \sigma^2_{\mathrm{out},\mathrm{NL}}
 &=\sigma_{\mathrm{in},p}^2+\sigma^2_{\mathrm{anc},\mathrm{NL}}
   +4\sigma_{\mathrm{sq}}^2+504\gamma^2\sigma_{\mathrm{sq}}^4
   \nonumber\\
 &\quad+\frac{18\gamma^2\sigma_{\mathrm{sq}}^2}
                 {\sigma_{\mathrm{in},p}^2}
       +\frac{36\gamma^2\sigma_{\mathrm{sq}}^2}
                 {\sigma^2_{\mathrm{anc},\mathrm{NL}}}.
 \label{eq:NLSQ_two_parameter}
\end{align}
This is the lowest output variance at fixed
$\sigma_{\mathrm{in},p}^2$ and $\sigma^2_{\mathrm{anc},\mathrm{NL}}$ under the stated noise model.
At finite resource squeezing, reducing $\sigma^2_{\mathrm{anc},\mathrm{NL}}$ increases the last term through the ancillary momentum fluctuations.
Similarly, stronger input $p$ squeezing increases its contribution through the input $x$ fluctuations. Both effects lead to finite optima.

\begin{figure}[thb]
 \centering
 \includegraphics[scale=1]{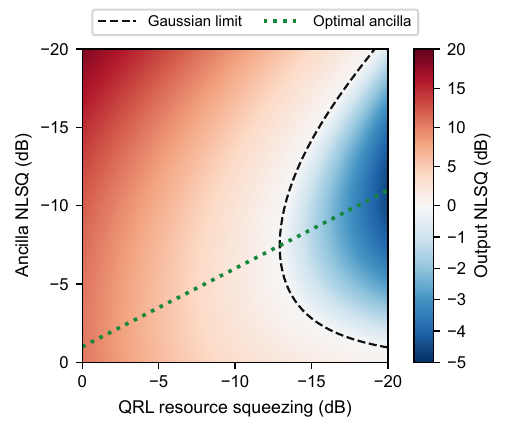}
 \caption{Output NLSQ for $\gamma=0.05$, with the pure input variance optimized.
 The black dashed contour is the Gaussian limit.
 The green dotted line gives the optimal ancilla at each QRL squeezing. Resource squeezing is normalized to the vacuum variance, whereas ancillary and output NLSQ are normalized to $\sigma_{\mathrm G}^2(\gamma)$.}
 \label{fig8}
\end{figure}

At fixed $\gamma$ and $\sigma_{\mathrm{sq}}^2$, the optimality conditions are
\begin{align}
 \frac{\partial(\sigma^2_{\mathrm{out},\mathrm{NL}})}
      {\partial(\sigma_{\mathrm{in},p}^2)}
 &=1-\frac{18\gamma^2\sigma_{\mathrm{sq}}^2}
                 {\sigma_{\mathrm{in},p}^4}=0,
 \nonumber\\
 \frac{\partial( \sigma^2_{\mathrm{out},\mathrm{NL}})}
      {\partial( \sigma^2_{\mathrm{anc},\mathrm{NL}})}
 &=1-\frac{36\gamma^2\sigma_{\mathrm{sq}}^2}
                 {\sigma^4_{\mathrm{anc},\mathrm{NL}}}=0.
 \label{eq:NLSQ_variance_stationarity}
\end{align}
Each dependence is strictly convex for positive variances, giving the
unique minimum
\begin{align}
 (\sigma_{\mathrm{in},p}^{\mathrm{opt}})^2
 &=3\sqrt{2}|\gamma|\sigma_{\mathrm{sq}},\quad
 (\sigma_{\mathrm{anc},\mathrm{NL}}^{\mathrm{opt}})^2
 =6|\gamma|\sigma_{\mathrm{sq}},
 \label{eq:NLSQ_optimal_variances}\\
 (\sigma_{\mathrm{out},\mathrm{NL}}^{\min})^2
 &=4\sigma_{\mathrm{sq}}^2
   +6(2+\sqrt{2})|\gamma|\sigma_{\mathrm{sq}}
 +504\gamma^2\sigma_{\mathrm{sq}}^4.
 \label{eq:NLSQ_minimum}
\end{align}
Figure~\ref{fig8} shows the output NLSQ as a function of QRL resource  squeezing and ancilla NLSQ in the case $\gamma = 0.05$.
The input variance is optimized at each point.
The green dotted line shows the ancillary NLSQ that minimizes
the output NLSQ at each QRL resource squeezing.
If the QRL squeezing is insufficient, the output NLSQ cannot fall below 0~dB, regardless of any ancillary NLSQ.

\begin{figure}[thb]
	\centering
	\includegraphics[scale=1]{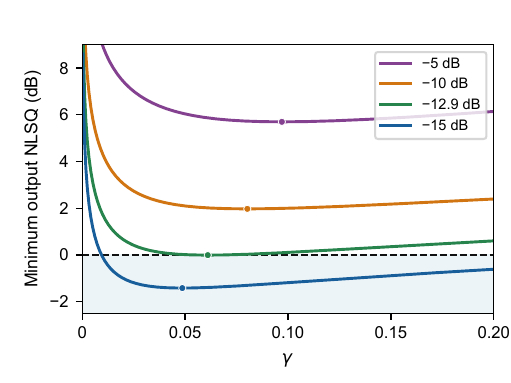}
	\caption{Minimum output NLSQ versus CPG strength for QRL resource squeezing of $-5$, $-10$, $-12.9$, and $-15$~dB.
		The input and ancilla are optimized independently at each $\gamma$ using Eq.~\eqref{eq:NLSQ_optimal_variances}.
		The dots mark the optimal CPG strengths given by Eq.~\eqref{eq:NLSQ_optimal_gamma}. The shaded region below 0~dB corresponds to output states with certified quantum non-Gaussianity.}
	\label{fig9}
\end{figure}

To find the smallest resource-squeezing requirement across gate strengths, we minimize $(\sigma_{\mathrm{out},\mathrm{NL}}^{\min})^2/\sigma^2_{\mathrm{G}}$ over $|\gamma|$.
Since $\sigma^2_{\mathrm{G}}(\gamma)\propto|\gamma|^{2/3}$, the optimality condition reduces to
\begin{align}
 2016|\gamma|^2\sigma_{\mathrm{sq}}^4
 +6(2+\sqrt{2})|\gamma|\sigma_{\mathrm{sq}}
 -8\sigma_{\mathrm{sq}}^2=0.
 \label{eq:NLSQ_gamma_stationarity}
\end{align}
The solution is
\begin{equation}
 |\gamma|_{\mathrm{opt}}=
 \frac{8\sigma_{\mathrm{sq}}}
 {3\!\left[2+\sqrt{2}
 +\sqrt{(2+\sqrt{2})^2+1792\sigma_{\mathrm{sq}}^4}\right]}.
 \label{eq:NLSQ_optimal_gamma}
\end{equation}
Evaluating the zero-dB boundary $(\sigma_{\mathrm{out},\mathrm{NL}}^{\min})^2(|\gamma|_{\mathrm{opt}})=\sigma_{\mathrm{G}}^2(|\gamma|_{\mathrm{opt}})$ gives a threshold QRL resource squeezing of $10\log_{10}(\sigma_{\mathrm{sq}}^2/\sigma_{\mathrm{vac}}^2) \simeq -12.9$~dB, with $|\gamma|_{\mathrm{opt}}\simeq0.061$ and an optimal ancillary NLSQ of $-7.1$~dB.
Figure~\ref{fig9} shows the optimized output NLSQ as a function of $\gamma$, with the input and ancillary squeezing optimized at each gate strength.
At $\gamma=0.05$ and $-15$~dB QRL resource squeezing, the minimum output NLSQ is $-1.4$~dB, attained with ancillary NLSQ of $-8.5$~dB and pure input squeezing of $-12.7$~dB.
We also determine the weakest ancillary NLSQ that allows the output to reach the Gaussian limit, optimizing the input squeezing and $\gamma$ in Eq.~\eqref{eq:NLSQ_two_parameter}.
For $-15$~dB QRL resource squeezing, this requirement is approximately $-2.7$~dB at $\gamma\simeq0.081$.

\section{Quantum teleportation with real-time adaptive feedforward}
\label{App:Teleportation}

\begin{figure}
	\centering
	\includegraphics[scale=1.0]{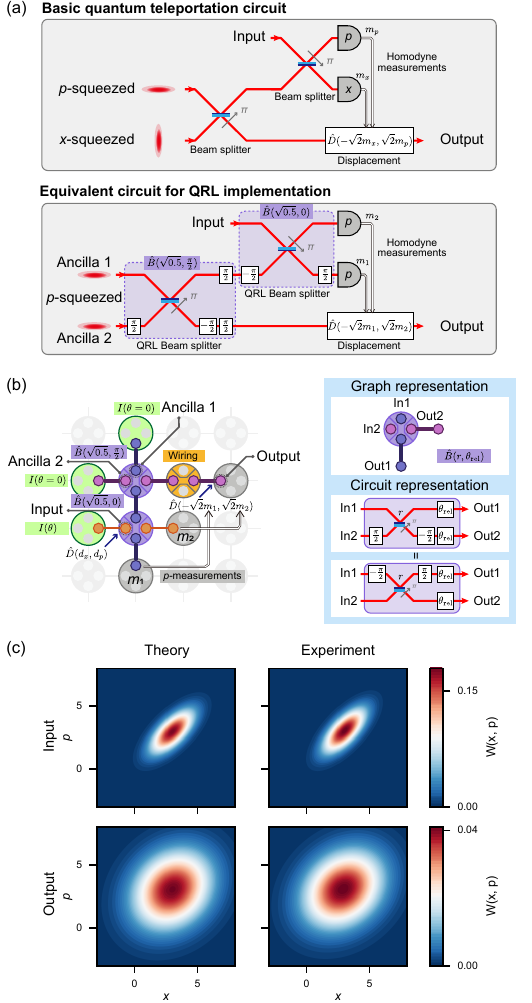}
	\caption{Quantum teleportation with real-time adaptive feedforward on the QRL architecture. (a) Circuit representation: the standard teleportation circuit (top) and its implementation on the QRL (bottom), taking into account additional phase rotations introduced by the beam splitters. (b) Corresponding graph implementation using adaptive feedforward. (c) Theoretical and experimental Wigner functions of input and output states.}
	\label{fig10}
\end{figure}

While individual macronode operations inherently incorporate quantum teleportation via intrinsic feedforward, demonstrating quantum teleportation using real-time adaptive (linear) feedforward serves as a benchmark to verify that the adaptive feedforward system operates as designed. In this appendix, we describe the implementation and experimental verification of quantum teleportation on the QRL architecture.
	
Figure~\ref{fig10}(a) illustrates quantum teleportation circuits with linear feedforward. The upper circuit shows the standard quantum teleportation circuit, while the lower circuit presents an equivalent configuration tailored for implementation on the QRL architecture, where additional phase rotations are incorporated into the beam splitter operations. Figure~\ref{fig10}(b) depicts the corresponding graph implementation with adaptive feedforward, along with the circuit representation of the beam splitters  on the QRL architecture. 

Since quantum teleportation requires two beam splitters, two homodyne measurements, and feedforward operations, its explicit execution on the QRL architecture involves multiple macronodes. An additional ``wiring'' operation is also required due to the causality constraint that adaptive feedforward cannot be applied to preceding time slots. The input state and two ancilla states (corresponding to the two squeezed states in Fig.~\ref{fig10}(a)) are prepared via initialization, yielding thermalized squeezed states with approximately $-1$~dB of squeezing and 5--6~dB of anti-squeezing. Displacement operations ($d_x$, $d_p$) are embedded into the input state. Furthermore, since beam splitters on a macronode introduce phase rotation, two $p$-squeezed ancilla states are prepared.

Figure~\ref{fig10}(c) shows representative reconstructed Wigner functions for input and teleported output states. Although accumulated noise across successive macronodes increases noise in the output state, the reconstructed mean matches that of the input, and the experimental Wigner functions agree well with theoretical predictions. A detailed quantitative analysis is summarized in Table~\ref{tab:tel_mean_var}, presenting measured and theoretical means and variances across various input states. Across all tested inputs, the experimental results exhibit good agreement with theoretical predictions, yielding fidelities exceeding 99\%. Table~\ref{tab:tel_in-out_fidelity} summarizes input-output teleportation fidelities. Due to accumulated noise, the overall input-output fidelity is around $0.54$, which agrees closely with the theoretical prediction of $0.551$.

\section{Squeezing operation with real-time adaptive feedforward}
\label{App:Squeezing}

\begin{figure}
	\centering
	\includegraphics[scale=1.0]{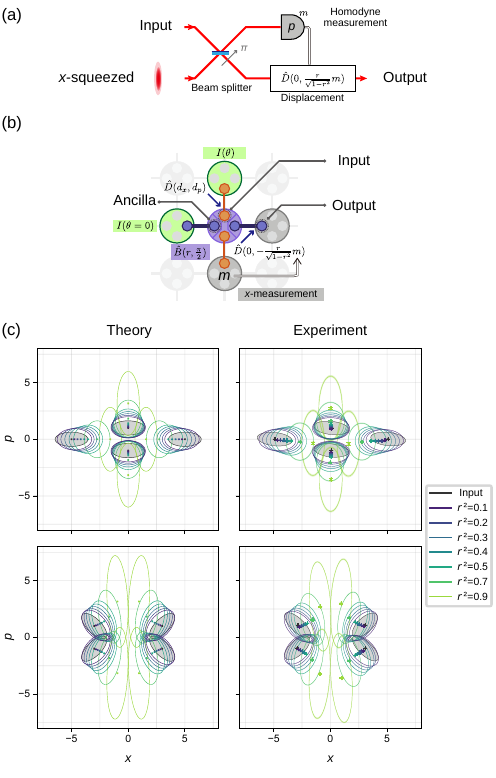}
	\caption{Squeezing operation with real-time adaptive feedforward on the QRL architecture. (a) Circuit representation of the squeezer. (b) Graph implementation on the QRL architecture. (c) Phase-space distribution and reconstructed ellipses for various input states and beam splitter reflectances $r^2$.}
	\label{fig11}
\end{figure}

As another demonstration of adaptive feedforward, we present a squeezing operation implemented via adaptive feedforward~\cite{filip2005measurement}. Figure~\ref{fig11}(a) shows the circuit representation of a squeezer, where the squeezing level is controlled by the beam splitter reflectance $r^2$. In this configuration, the input $x$ quadrature is squeezed ($\hat{x} \rightarrow \sqrt{1-r^2} \hat{x}$) while the input $p$ quadrature is anti-squeezed ($\hat{p} \rightarrow \hat{p}/\sqrt{1-r^2}$), up to additional noise introduced by the finite squeezing of the ancilla states. Figure~\ref{fig11}(b) depicts the corresponding graph implementation on the QRL architecture using adaptive feedforward. 

Figure~\ref{fig11}(c) presents the experimental results for eight different input states across seven different settings of the beam splitter reflectance $r^2$, with each panel showing four input conditions. The radii of the ellipses represent the corresponding standard deviations in phase space. These results show that $x$-squeezing operations with degrees determined by $r$ are applied to the input states, and the experimental results exhibit good agreement with theoretical predictions. The comprehensive dataset is summarized in Table~\ref{tab:sq_mean_var}.

\begin{figure*}
	\centering
	\includegraphics[scale=1]{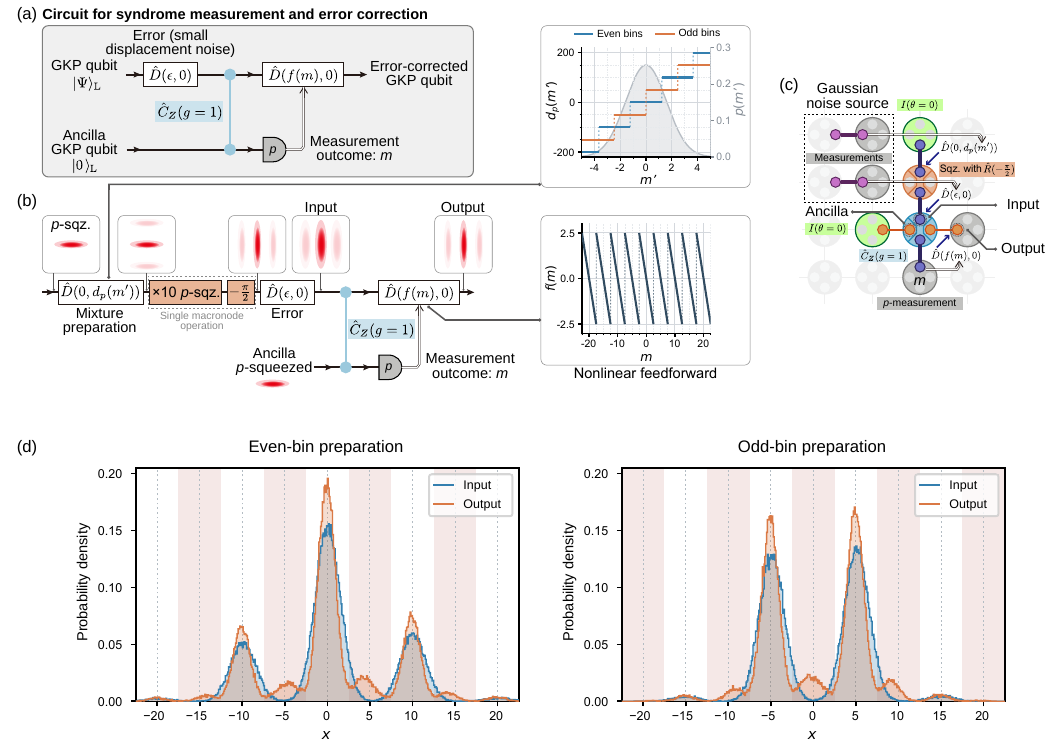}
	\caption{Real-time nonlinear feedforward in a simplified Steane-type error-correction circuit with Gaussian-state mixtures.
		(a) Steane-type GKP error-correction circuit for small displacement errors in the $x$ quadrature.
		(b) Simplified circuit implemented in this experiment. The phase-space sketches illustrate even-bin preparation. The insets show the functions used for mixture preparation and modular feedforward.
		(c) Graph implementation on the QRL architecture.
		(d) Measured $x$-quadrature distributions before the $\hat C_Z$ gate (Input) and after modular feedforward (Output) for even-bin (left) and odd-bin (right) preparations. The input distributions include the applied displacement noise. The shaded regions indicate opposite-parity decision bins.
	}
	\label{fig12}
\end{figure*}

\section{Real-time nonlinear feedforward in a simplified Steane-type error-correction circuit}
\label{App:ErrorCorrection}

As an example of real-time nonlinear feedforward, we implement a modular displacement inspired by Steane-type GKP error correction for a single quadrature~\cite{gottesman2001encoding,noh2022low}.
The ideal circuit in Fig.~\ref{fig12}(a) uses GKP states for both the data and ancilla modes to extract a syndrome and correct small displacement errors in the $x$ quadrature.

Figures~\ref{fig12}(b) and \ref{fig12}(c) show our circuit and its implementation on the QRL, respectively.
The input is prepared as a statistical mixture of displaced squeezed states.
First, a $p$-squeezed state is displaced by $\hat D(0,d_p(m'))$, where the stepwise function $d_p(m')$ maps a Gaussian random variable $m'$ to discrete displacement values.
A second random displacement, $\hat D(\epsilon,0)$, simulates displacement noise in the $x$ quadrature.
The Gaussian random variables are obtained by homodyne measurements of individual modes of EPR pairs, whose marginal states are thermal.

These two random displacements require two macronodes because our device supports feedforward conditioned on only one random variable per adaptive operation parameter.
The second macronode also applies $p$ squeezing by an amplitude factor of 10 to suppress the contribution of the first macronode to the final $x$-quadrature noise.
This squeezing operation is accompanied by a rotation of $-\pi/2$ in our QRL implementation, which is why we initially prepare a $p$-squeezed state~\cite{yokoyama2025afullstack}.
The resulting noisy input is coupled to a $p$-squeezed ancilla via $\hat C_Z(g=1)$, followed by a $p$-quadrature measurement of the ancilla.
The measurement outcome $m$ determines the corrective displacement $\hat D(f(m),0)$ through the periodic function $f(m)$ shown in Fig.~\ref{fig12}(b).

Figure~\ref{fig12}(d) shows the measured $x$-quadrature distributions before the $\hat C_Z$ gate and after modular feedforward.
For both even-bin and odd-bin preparations, the output peaks are narrower and more concentrated around the bin centers than the input peaks broadened by displacement noise.
However, the output also develops peaks at the centers of opposite-parity bins, corresponding to bit-flip-like errors.
These results demonstrate real-time modular feedforward in the presence of random displacement noise.

\clearpage

\begin{table*}[t]
	\centering
	\caption{Reconstructed means, covariances, and fidelity for quantum teleportation across various input states. The superscripts ``exp'' and ``th'' denote experimental and theoretical values, respectively.}
	\label{tab:tel_mean_var}
	\begin{tabular*}{\textwidth}{@{\extracolsep{\fill}}rrrcrrrrrccrc@{}}
		\toprule
		$d_x$ & $d_p$ & \C{$\theta$} & I/O & \C{$d_x^\textrm{exp}$} & \C{$d_p^\textrm{exp}$}  & $\bigl(\sigma_x^\textrm{exp}\bigr)^2$ & $\bigl(\sigma_p^\textrm{exp}\bigr)^2$ & \C{$\sigma_{xp}^\textrm{exp}$} & $\bigl(\sigma_x^\textrm{th}\bigr)^2$ & $\bigl(\sigma_p^\textrm{th}\bigr)^2$ & $\sigma_{xp}^\textrm{th}$ & Fidelity \\
		\midrule
		3 & 3 & 0.785 & in & $3.02 \pm 0.01$ & $3.08 \pm 0.01$ & $1.18 \pm 0.02$ & $1.30 \pm 0.03$ & $0.86 \pm 0.02$ & $1.24$ & $1.24$ & $0.85$ & $0.9967 \pm 0.0014$ \\
		3 & 3 & 0.785 & out & $2.90 \pm 0.03$ & $3.03 \pm 0.04$ & $4.12 \pm 0.05$ & $3.90 \pm 0.06$ & $0.97 \pm 0.04$ & $3.96$ & $3.96$ & $0.85$ & $0.9985 \pm 0.0006$ \\
		$-3$ & 3 & 0.785 & in & $-2.98 \pm 0.01$ & $3.08 \pm 0.01$ & $1.15 \pm 0.02$ & $1.30 \pm 0.03$ & $0.85 \pm 0.02$ & $1.24$ & $1.24$ & $0.85$ & $0.9961 \pm 0.0011$ \\
		$-3$ & 3 & 0.785 & out & $-3.13 \pm 0.03$ & $3.01 \pm 0.04$ & $4.11 \pm 0.06$ & $3.93 \pm 0.06$ & $0.95 \pm 0.04$ & $3.96$ & $3.96$ & $0.85$ & $0.9983 \pm 0.0006$ \\
		$-3$ & $-3$ & 0.785 & in & $-2.97 \pm 0.01$ & $-2.93 \pm 0.01$ & $1.11 \pm 0.02$ & $1.30 \pm 0.03$ & $0.80 \pm 0.01$ & $1.24$ & $1.24$ & $0.85$ & $0.9957 \pm 0.0012$ \\
		$-3$ & $-3$ & 0.785 & out & $-3.09 \pm 0.03$ & $-3.00 \pm 0.04$ & $4.21 \pm 0.06$ & $4.06 \pm 0.06$ & $0.96 \pm 0.04$ & $3.96$ & $3.96$ & $0.85$ & $0.9987 \pm 0.0004$ \\
		3 & $-3$ & 0.785 & in & $3.02 \pm 0.01$ & $-2.92 \pm 0.01$ & $1.12 \pm 0.02$ & $1.28 \pm 0.02$ & $0.79 \pm 0.02$ & $1.24$ & $1.24$ & $0.85$ & $0.9959 \pm 0.0012$ \\
		3 & $-3$ & 0.785 & out & $2.88 \pm 0.03$ & $-3.01 \pm 0.04$ & $4.22 \pm 0.06$ & $4.03 \pm 0.06$ & $0.96 \pm 0.04$ & $3.96$ & $3.96$ & $0.85$ & $0.9983 \pm 0.0005$ \\
		3 & 3 & 0.000 & in & $3.06 \pm 0.01$ & $3.05 \pm 0.01$ & $1.75 \pm 0.02$ & $0.42 \pm 0.01$ & $0.05 \pm 0.02$ & $2.08$ & $0.39$ & $0.00$ & $0.9932 \pm 0.0011$ \\
		3 & 3 & 0.000 & out & $2.90 \pm 0.04$ & $2.94 \pm 0.04$ & $4.52 \pm 0.05$ & $3.10 \pm 0.05$ & $0.01 \pm 0.04$ & $4.81$ & $3.11$ & $0.00$ & $0.9984 \pm 0.0005$ \\
		3 & 3 & 3.140 & in & $3.06 \pm 0.01$ & $3.06 \pm 0.01$ & $1.75 \pm 0.03$ & $0.41 \pm 0.01$ & $0.05 \pm 0.02$ & $2.08$ & $0.39$ & $0.00$ & $0.9925 \pm 0.0014$ \\
		3 & 3 & 3.140 & out & $2.82 \pm 0.03$ & $2.95 \pm 0.04$ & $4.51 \pm 0.06$ & $3.10 \pm 0.05$ & $0.02 \pm 0.04$ & $4.81$ & $3.11$ & $0.00$ & $0.9973 \pm 0.0008$ \\
		3 & 3 & $-0.785$ & in & $3.00 \pm 0.01$ & $2.98 \pm 0.01$ & $1.30 \pm 0.02$ & $1.12 \pm 0.02$ & $-0.82 \pm 0.01$ & $1.24$ & $1.24$ & $-0.85$ & $0.9972 \pm 0.0009$ \\
		3 & 3 & $-0.785$ & out & $2.85 \pm 0.03$ & $2.91 \pm 0.04$ & $3.78 \pm 0.06$ & $4.00 \pm 0.05$ & $-0.73 \pm 0.04$ & $3.96$ & $3.96$ & $-0.85$ & $0.9969 \pm 0.0010$ \\
		3 & 3 & 1.050 & in & $2.98 \pm 0.01$ & $3.08 \pm 0.02$ & $0.75 \pm 0.01$ & $1.85 \pm 0.03$ & $0.78 \pm 0.02$ & $0.81$ & $1.66$ & $0.73$ & $0.9941 \pm 0.0014$ \\
		3 & 3 & 1.050 & out & $2.81 \pm 0.03$ & $3.07 \pm 0.03$ & $3.67 \pm 0.05$ & $4.51 \pm 0.07$ & $0.95 \pm 0.04$ & $3.53$ & $4.39$ & $0.73$ & $0.9959 \pm 0.0012$ \\
		3 & 3 & 0.524 & in & $3.04 \pm 0.01$ & $3.07 \pm 0.01$ & $1.50 \pm 0.02$ & $0.79 \pm 0.02$ & $0.61 \pm 0.01$ & $1.66$ & $0.81$ & $0.73$ & $0.9947 \pm 0.0014$ \\
		3 & 3 & 0.524 & out & $2.91 \pm 0.03$ & $2.98 \pm 0.03$ & $4.64 \pm 0.06$ & $3.56 \pm 0.06$ & $0.76 \pm 0.04$ & $4.38$ & $3.54$ & $0.73$ & $0.9989 \pm 0.0004$ \\
		\bottomrule
	\end{tabular*}
\end{table*}

\begin{table}[t]
	\centering
	\caption{Input and output fidelities of quantum teleportation.}
	\label{tab:tel_in-out_fidelity}
	\begin{tabular}{rrrcc}
		\toprule
		$d_x$ & $d_p$ & \C{$\theta$} & In-Out fidelity & Theory \\
		\midrule
		3 & 3 & 0.785 & $0.542 \pm 0.015$ & $0.551$ \\
		$-3$ & 3 & 0.785 & $0.541 \pm 0.014$ & $0.551$ \\
		$-3$ & $-3$ & 0.785 & $0.540 \pm 0.013$ & $0.551$ \\
		3 & $-3$ & 0.785 & $0.541 \pm 0.015$ & $0.551$ \\
		3 & 3 & 0.000 & $0.547 \pm 0.006$ & $0.551$ \\
		3 & 3 & 3.140 & $0.542 \pm 0.006$ & $0.551$ \\
		3 & 3 & $-0.785$ & $0.545 \pm 0.015$ & $0.551$ \\
		3 & 3 & 1.050 & $0.531 \pm 0.010$ & $0.551$ \\
		3 & 3 & 0.524 & $0.552 \pm 0.012$ & $0.551$ \\
		\bottomrule
	\end{tabular}
\end{table}

\begin{table*}[t]
	\centering
	\caption{Reconstructed means, covariances, and fidelities of squeezing operations across various input states and beam splitter reflectances $r^2$. The superscripts ``exp'' and ``th'' denote experimental and theoretical values, respectively. $\mathcal{F}$  denotes the fidelity between the experimental and theoretical states, while $\mathcal{F}_\text{IO}^\text{exp}$ and $\mathcal{F}_\text{IO}^\text{th}$ denote the experimental and theoretical fidelities between the input and output states, respectively. }
	\label{tab:sq_mean_var}
	\resizebox{\textwidth}{!}{%
		\begin{tabular}{rrrrrrrrrrrrrrrrrr}
			\toprule
			$d_x$ & $d_p$ & $\theta$ & $r^2$ & $\text{I/O}$ & \C{$d_{x}^\text{exp}$} & \C{$d_{p}^\text{exp}$} & $d_{x}^\text{th}$ & $d_{p}^\text{th}$ & \C{$\bigl(\sigma_{x}^\text{exp}\bigr)^2$} & \C{$\bigl(\sigma_{p}^\text{exp}\bigr)^2$} & \C{$\sigma_{xp}^\text{exp}$} & $\bigl(\sigma_{x}^\text{th}\bigr)^2$ & $\bigl(\sigma_{p}^\text{th}\bigr)^2$ & $\sigma_{xp}^\text{th}$ & \C{$\mathcal{F}$} & \C{$\mathcal{F}_{\text{IO}}^\text{exp}$} & \C{$\mathcal{F}_\text{IO}^\text{th}$} \\
			\midrule
			$5$ & $0$ & 0 &  & in & $5.10 \pm 0.02$ & $0.03 \pm 0.01$ & $5.00$ & $0.00$ & $2.35 \pm 0.03$ & $0.37 \pm 0.01$ & $-0.22 \pm 0.02$ & $2.08$ & $0.39$ & $0.00$ & $0.9859 \pm 0.0019$ &  &  \\
			$5$ & $0$ & 0 & $0.9$ & out & $1.60 \pm 0.01$ & $-0.38 \pm 0.10$ & $1.58$ & $0.00$ & $1.02 \pm 0.02$ & $8.22 \pm 0.14$ & $0.02 \pm 0.05$ & $0.95$ & $7.78$ & $0.00$ & $0.9938 \pm 0.0028$ & $0.0615 \pm 0.0019$ & $0.0609$ \\
			$5$ & $0$ & 0 & $0.7$ & out & $2.77 \pm 0.01$ & $-0.21 \pm 0.05$ & $2.74$ & $0.00$ & $1.45 \pm 0.02$ & $2.64 \pm 0.04$ & $0.00 \pm 0.02$ & $1.29$ & $2.59$ & $0.00$ & $0.9936 \pm 0.0023$ & $0.3047 \pm 0.0060$ & $0.3144$ \\
			$5$ & $0$ & 0 & $0.5$ & out & $3.56 \pm 0.02$ & $-0.15 \pm 0.04$ & $3.54$ & $0.00$ & $1.88 \pm 0.03$ & $1.60 \pm 0.02$ & $-0.02 \pm 0.02$ & $1.63$ & $1.56$ & $0.00$ & $0.9932 \pm 0.0022$ & $0.5662 \pm 0.0082$ & $0.5991$ \\
			$5$ & $0$ & 0 & $0.4$ & out & $3.93 \pm 0.02$ & $-0.14 \pm 0.03$ & $3.87$ & $0.00$ & $2.11 \pm 0.03$ & $1.35 \pm 0.02$ & $-0.01 \pm 0.02$ & $1.79$ & $1.30$ & $0.00$ & $0.9918 \pm 0.0019$ & $0.6759 \pm 0.0079$ & $0.7147$ \\
			$5$ & $0$ & 0 & $0.3$ & out & $4.23 \pm 0.02$ & $-0.14 \pm 0.03$ & $4.18$ & $0.00$ & $2.32 \pm 0.03$ & $1.16 \pm 0.02$ & $-0.04 \pm 0.02$ & $1.96$ & $1.11$ & $0.00$ & $0.9915 \pm 0.0021$ & $0.7584 \pm 0.0078$ & $0.8048$ \\
			$5$ & $0$ & 0 & $0.2$ & out & $4.51 \pm 0.02$ & $-0.13 \pm 0.03$ & $4.47$ & $0.00$ & $2.51 \pm 0.04$ & $0.98 \pm 0.01$ & $-0.04 \pm 0.02$ & $2.13$ & $0.97$ & $0.00$ & $0.9915 \pm 0.0021$ & $0.8228 \pm 0.0067$ & $0.8692$ \\
			$5$ & $0$ & 0 & $0.1$ & out & $4.79 \pm 0.02$ & $-0.08 \pm 0.03$ & $4.74$ & $0.00$ & $2.71 \pm 0.04$ & $0.90 \pm 0.01$ & $-0.06 \pm 0.02$ & $2.30$ & $0.86$ & $0.00$ & $0.9935 \pm 0.0019$ & $0.8673 \pm 0.0071$ & $0.9101$ \\
			$-5$ & $0$ & 0 &  & in & $-4.91 \pm 0.02$ & $0.01 \pm 0.01$ & $-5.00$ & $0.00$ & $2.36 \pm 0.04$ & $0.37 \pm 0.01$ & $-0.21 \pm 0.02$ & $2.08$ & $0.39$ & $0.00$ & $0.9868 \pm 0.0018$ &  &  \\
			$-5$ & $0$ & 0 & $0.9$ & out & $-1.54 \pm 0.01$ & $-0.33 \pm 0.10$ & $-1.58$ & $0.00$ & $1.02 \pm 0.01$ & $8.21 \pm 0.13$ & $0.02 \pm 0.06$ & $0.95$ & $7.78$ & $0.00$ & $0.9947 \pm 0.0024$ & $0.0711 \pm 0.0021$ & $0.0609$ \\
			$-5$ & $0$ & 0 & $0.7$ & out & $-2.69 \pm 0.01$ & $-0.20 \pm 0.06$ & $-2.74$ & $0.00$ & $1.46 \pm 0.02$ & $2.71 \pm 0.04$ & $0.00 \pm 0.02$ & $1.29$ & $2.59$ & $0.00$ & $0.9928 \pm 0.0025$ & $0.3280 \pm 0.0062$ & $0.3144$ \\
			$-5$ & $0$ & 0 & $0.5$ & out & $-3.48 \pm 0.01$ & $-0.14 \pm 0.04$ & $-3.54$ & $0.00$ & $1.89 \pm 0.03$ & $1.59 \pm 0.02$ & $-0.02 \pm 0.02$ & $1.63$ & $1.56$ & $0.00$ & $0.9928 \pm 0.0023$ & $0.5938 \pm 0.0078$ & $0.5991$ \\
			$-5$ & $0$ & 0 & $0.4$ & out & $-3.85 \pm 0.01$ & $-0.10 \pm 0.04$ & $-3.87$ & $0.00$ & $2.06 \pm 0.03$ & $1.37 \pm 0.02$ & $-0.02 \pm 0.02$ & $1.79$ & $1.30$ & $0.00$ & $0.9946 \pm 0.0018$ & $0.7016 \pm 0.0083$ & $0.7147$ \\
			$-5$ & $0$ & 0 & $0.3$ & out & $-4.12 \pm 0.01$ & $-0.09 \pm 0.03$ & $-4.18$ & $0.00$ & $2.31 \pm 0.03$ & $1.14 \pm 0.02$ & $-0.03 \pm 0.02$ & $1.96$ & $1.11$ & $0.00$ & $0.9939 \pm 0.0018$ & $0.7771 \pm 0.0078$ & $0.8048$ \\
			$-5$ & $0$ & 0 & $0.2$ & out & $-4.41 \pm 0.02$ & $-0.07 \pm 0.03$ & $-4.47$ & $0.00$ & $2.47 \pm 0.03$ & $1.01 \pm 0.01$ & $-0.06 \pm 0.02$ & $2.13$ & $0.97$ & $0.00$ & $0.9948 \pm 0.0015$ & $0.8413 \pm 0.0065$ & $0.8692$ \\
			$-5$ & $0$ & 0 & $0.1$ & out & $-4.68 \pm 0.01$ & $-0.07 \pm 0.03$ & $-4.74$ & $0.00$ & $2.65 \pm 0.04$ & $0.89 \pm 0.01$ & $-0.07 \pm 0.02$ & $2.30$ & $0.86$ & $0.00$ & $0.9946 \pm 0.0019$ & $0.8787 \pm 0.0064$ & $0.9101$ \\
			$0$ & $1$ & 0 &  & in & $0.09 \pm 0.02$ & $1.01 \pm 0.01$ & $0.00$ & $1.00$ & $2.36 \pm 0.03$ & $0.36 \pm 0.01$ & $-0.22 \pm 0.02$ & $2.08$ & $0.39$ & $0.00$ & $0.9856 \pm 0.0020$ &  &  \\
			$0$ & $1$ & 0 & $0.9$ & out & $0.01 \pm 0.01$ & $2.73 \pm 0.09$ & $0.00$ & $3.16$ & $1.07 \pm 0.01$ & $8.07 \pm 0.13$ & $0.03 \pm 0.06$ & $0.95$ & $7.78$ & $0.00$ & $0.9914 \pm 0.0030$ & $0.3259 \pm 0.0058$ & $0.3148$ \\
			$0$ & $1$ & 0 & $0.7$ & out & $0.01 \pm 0.01$ & $1.60 \pm 0.05$ & $0.00$ & $1.83$ & $1.50 \pm 0.02$ & $2.74 \pm 0.04$ & $0.01 \pm 0.03$ & $1.29$ & $2.59$ & $0.00$ & $0.9914 \pm 0.0026$ & $0.5908 \pm 0.0067$ & $0.5991$ \\
			$0$ & $1$ & 0 & $0.5$ & out & $0.03 \pm 0.01$ & $1.30 \pm 0.04$ & $0.00$ & $1.41$ & $1.89 \pm 0.02$ & $1.60 \pm 0.02$ & $-0.03 \pm 0.02$ & $1.63$ & $1.56$ & $0.00$ & $0.9944 \pm 0.0020$ & $0.7446 \pm 0.0072$ & $0.7655$ \\
			$0$ & $1$ & 0 & $0.4$ & out & $0.05 \pm 0.02$ & $1.17 \pm 0.04$ & $0.00$ & $1.29$ & $2.10 \pm 0.03$ & $1.34 \pm 0.02$ & $-0.04 \pm 0.02$ & $1.79$ & $1.30$ & $0.00$ & $0.9931 \pm 0.0025$ & $0.7939 \pm 0.0073$ & $0.8210$ \\
			$0$ & $1$ & 0 & $0.3$ & out & $0.06 \pm 0.02$ & $1.09 \pm 0.04$ & $0.00$ & $1.20$ & $2.29 \pm 0.03$ & $1.14 \pm 0.02$ & $-0.04 \pm 0.02$ & $1.96$ & $1.11$ & $0.00$ & $0.9935 \pm 0.0023$ & $0.8341 \pm 0.0064$ & $0.8629$ \\
			$0$ & $1$ & 0 & $0.2$ & out & $0.08 \pm 0.02$ & $1.03 \pm 0.03$ & $0.00$ & $1.12$ & $2.49 \pm 0.04$ & $1.00 \pm 0.01$ & $-0.06 \pm 0.02$ & $2.13$ & $0.97$ & $0.00$ & $0.9936 \pm 0.0017$ & $0.8639 \pm 0.0061$ & $0.8939$ \\
			$0$ & $1$ & 0 & $0.1$ & out & $0.06 \pm 0.02$ & $0.96 \pm 0.03$ & $0.00$ & $1.05$ & $2.71 \pm 0.04$ & $0.91 \pm 0.01$ & $-0.05 \pm 0.02$ & $2.30$ & $0.86$ & $0.00$ & $0.9927 \pm 0.0019$ & $0.8754 \pm 0.0069$ & $0.9159$ \\
			$0$ & $-1$ & 0 &  & in & $0.08 \pm 0.02$ & $-0.99 \pm 0.01$ & $0.00$ & $-1.00$ & $2.37 \pm 0.03$ & $0.36 \pm 0.01$ & $-0.21 \pm 0.02$ & $2.08$ & $0.39$ & $0.00$ & $0.9864 \pm 0.0019$ &  &  \\
			$0$ & $-1$ & 0 & $0.9$ & out & $0.03 \pm 0.01$ & $-3.54 \pm 0.08$ & $0.00$ & $-3.16$ & $1.02 \pm 0.02$ & $7.96 \pm 0.13$ & $0.03 \pm 0.05$ & $0.95$ & $7.78$ & $0.00$ & $0.9940 \pm 0.0023$ & $0.2620 \pm 0.0075$ & $0.3148$ \\
			$0$ & $-1$ & 0 & $0.7$ & out & $-0.02 \pm 0.01$ & $-2.02 \pm 0.05$ & $0.00$ & $-1.83$ & $1.49 \pm 0.02$ & $2.77 \pm 0.03$ & $0.02 \pm 0.03$ & $1.29$ & $2.59$ & $0.00$ & $0.9925 \pm 0.0022$ & $0.5267 \pm 0.0102$ & $0.5991$ \\
			$0$ & $-1$ & 0 & $0.5$ & out & $0.04 \pm 0.02$ & $-1.57 \pm 0.04$ & $0.00$ & $-1.41$ & $1.92 \pm 0.03$ & $1.63 \pm 0.03$ & $0.02 \pm 0.02$ & $1.63$ & $1.56$ & $0.00$ & $0.9918 \pm 0.0022$ & $0.6884 \pm 0.0104$ & $0.7655$ \\
			$0$ & $-1$ & 0 & $0.4$ & out & $0.03 \pm 0.02$ & $-1.42 \pm 0.04$ & $0.00$ & $-1.29$ & $2.08 \pm 0.03$ & $1.36 \pm 0.02$ & $-0.03 \pm 0.02$ & $1.79$ & $1.30$ & $0.00$ & $0.9931 \pm 0.0022$ & $0.7567 \pm 0.0107$ & $0.8210$ \\
			$0$ & $-1$ & 0 & $0.3$ & out & $0.05 \pm 0.02$ & $-1.31 \pm 0.03$ & $0.00$ & $-1.20$ & $2.27 \pm 0.03$ & $1.18 \pm 0.01$ & $-0.06 \pm 0.02$ & $1.96$ & $1.11$ & $0.00$ & $0.9932 \pm 0.0017$ & $0.8049 \pm 0.0099$ & $0.8629$ \\
			$0$ & $-1$ & 0 & $0.2$ & out & $0.04 \pm 0.02$ & $-1.21 \pm 0.03$ & $0.00$ & $-1.12$ & $2.48 \pm 0.04$ & $0.99 \pm 0.01$ & $-0.05 \pm 0.02$ & $2.13$ & $0.97$ & $0.00$ & $0.9944 \pm 0.0016$ & $0.8472 \pm 0.0072$ & $0.8939$ \\
			$0$ & $-1$ & 0 & $0.1$ & out & $0.05 \pm 0.02$ & $-1.12 \pm 0.03$ & $0.00$ & $-1.05$ & $2.69 \pm 0.04$ & $0.90 \pm 0.01$ & $-0.06 \pm 0.02$ & $2.30$ & $0.86$ & $0.00$ & $0.9942 \pm 0.0016$ & $0.8691 \pm 0.0073$ & $0.9159$ \\
			$3$ & $1$ & $\tfrac{\pi}{4}$ &  & in & $3.05 \pm 0.01$ & $1.08 \pm 0.01$ & $3.00$ & $1.00$ & $1.23 \pm 0.02$ & $1.13 \pm 0.02$ & $0.75 \pm 0.02$ & $1.24$ & $1.24$ & $0.85$ & $0.9958 \pm 0.0013$ &  &  \\
			$3$ & $1$ & $\tfrac{\pi}{4}$ & $0.9$ & out & $0.94 \pm 0.01$ & $2.99 \pm 0.07$ & $0.95$ & $3.16$ & $0.89 \pm 0.02$ & $15.29 \pm 0.28$ & $0.79 \pm 0.09$ & $0.86$ & $16.24$ & $0.85$ & $0.9985 \pm 0.0005$ & $0.0980 \pm 0.0043$ & $0.0922$ \\
			$3$ & $1$ & $\tfrac{\pi}{4}$ & $0.7$ & out & $1.65 \pm 0.01$ & $1.72 \pm 0.04$ & $1.64$ & $1.83$ & $1.02 \pm 0.01$ & $5.15 \pm 0.10$ & $0.81 \pm 0.04$ & $1.03$ & $5.41$ & $0.85$ & $0.9987 \pm 0.0006$ & $0.3347 \pm 0.0101$ & $0.3177$ \\
			$3$ & $1$ & $\tfrac{\pi}{4}$ & $0.5$ & out & $2.18 \pm 0.01$ & $1.35 \pm 0.03$ & $2.12$ & $1.41$ & $1.20 \pm 0.02$ & $3.09 \pm 0.05$ & $0.82 \pm 0.03$ & $1.20$ & $3.25$ & $0.85$ & $0.9977 \pm 0.0008$ & $0.6135 \pm 0.0129$ & $0.5773$ \\
			$3$ & $1$ & $\tfrac{\pi}{4}$ & $0.4$ & out & $2.34 \pm 0.01$ & $1.24 \pm 0.03$ & $2.32$ & $1.29$ & $1.29 \pm 0.02$ & $2.57 \pm 0.05$ & $0.82 \pm 0.02$ & $1.29$ & $2.71$ & $0.85$ & $0.9989 \pm 0.0005$ & $0.7159 \pm 0.0127$ & $0.6944$ \\
			$3$ & $1$ & $\tfrac{\pi}{4}$ & $0.3$ & out & $2.55 \pm 0.01$ & $1.15 \pm 0.03$ & $2.51$ & $1.20$ & $1.38 \pm 0.02$ & $2.22 \pm 0.04$ & $0.83 \pm 0.02$ & $1.37$ & $2.32$ & $0.85$ & $0.9984 \pm 0.0008$ & $0.8173 \pm 0.0117$ & $0.7914$ \\
			$3$ & $1$ & $\tfrac{\pi}{4}$ & $0.2$ & out & $2.70 \pm 0.01$ & $1.08 \pm 0.02$ & $2.68$ & $1.12$ & $1.44 \pm 0.02$ & $1.92 \pm 0.04$ & $0.80 \pm 0.02$ & $1.46$ & $2.03$ & $0.85$ & $0.9988 \pm 0.0004$ & $0.8858 \pm 0.0098$ & $0.8637$ \\
			$3$ & $1$ & $\tfrac{\pi}{4}$ & $0.1$ & out & $2.92 \pm 0.01$ & $1.02 \pm 0.02$ & $2.85$ & $1.05$ & $1.51 \pm 0.02$ & $1.71 \pm 0.03$ & $0.80 \pm 0.02$ & $1.54$ & $1.80$ & $0.85$ & $0.9973 \pm 0.0009$ & $0.9279 \pm 0.0090$ & $0.9097$ \\
			$-3$ & $1$ & $-\tfrac{\pi}{4}$ &  & in & $-2.89 \pm 0.01$ & $1.06 \pm 0.02$ & $-3.00$ & $1.00$ & $1.32 \pm 0.02$ & $1.26 \pm 0.02$ & $-0.95 \pm 0.02$ & $1.24$ & $1.24$ & $-0.85$ & $0.9867 \pm 0.0036$ &  &  \\
			$-3$ & $1$ & $-\tfrac{\pi}{4}$ & $0.9$ & out & $-0.90 \pm 0.01$ & $2.72 \pm 0.04$ & $-0.95$ & $3.16$ & $0.93 \pm 0.01$ & $15.52 \pm 0.31$ & $-0.97 \pm 0.09$ & $0.86$ & $16.24$ & $-0.85$ & $0.9951 \pm 0.0010$ & $0.1089 \pm 0.0041$ & $0.0922$ \\
			$-3$ & $1$ & $-\tfrac{\pi}{4}$ & $0.7$ & out & $-1.58 \pm 0.01$ & $1.57 \pm 0.02$ & $-1.64$ & $1.83$ & $1.20 \pm 0.02$ & $5.27 \pm 0.11$ & $-0.90 \pm 0.03$ & $1.03$ & $5.41$ & $-0.85$ & $0.9935 \pm 0.0009$ & $0.3601 \pm 0.0117$ & $0.3177$ \\
			$-3$ & $1$ & $-\tfrac{\pi}{4}$ & $0.5$ & out & $-2.03 \pm 0.01$ & $1.24 \pm 0.01$ & $-2.12$ & $1.41$ & $1.39 \pm 0.02$ & $3.21 \pm 0.06$ & $-0.90 \pm 0.03$ & $1.20$ & $3.25$ & $-0.85$ & $0.9938 \pm 0.0010$ & $0.5990 \pm 0.0154$ & $0.5773$ \\
			$-3$ & $1$ & $-\tfrac{\pi}{4}$ & $0.4$ & out & $-2.25 \pm 0.02$ & $1.15 \pm 0.02$ & $-2.32$ & $1.29$ & $1.48 \pm 0.02$ & $2.71 \pm 0.06$ & $-0.93 \pm 0.02$ & $1.29$ & $2.71$ & $-0.85$ & $0.9951 \pm 0.0007$ & $0.7139 \pm 0.0134$ & $0.6944$ \\
			$-3$ & $1$ & $-\tfrac{\pi}{4}$ & $0.3$ & out & $-2.42 \pm 0.01$ & $1.06 \pm 0.02$ & $-2.51$ & $1.20$ & $1.58 \pm 0.02$ & $2.33 \pm 0.04$ & $-0.93 \pm 0.02$ & $1.37$ & $2.32$ & $-0.85$ & $0.9948 \pm 0.0007$ & $0.7931 \pm 0.0162$ & $0.7914$ \\
			$-3$ & $1$ & $-\tfrac{\pi}{4}$ & $0.2$ & out & $-2.59 \pm 0.01$ & $1.00 \pm 0.02$ & $-2.68$ & $1.12$ & $1.70 \pm 0.03$ & $2.05 \pm 0.04$ & $-0.93 \pm 0.02$ & $1.46$ & $2.03$ & $-0.85$ & $0.9944 \pm 0.0009$ & $0.8447 \pm 0.0154$ & $0.8637$ \\
			$-3$ & $1$ & $-\tfrac{\pi}{4}$ & $0.1$ & out & $-2.74 \pm 0.01$ & $0.95 \pm 0.01$ & $-2.85$ & $1.05$ & $1.80 \pm 0.03$ & $1.85 \pm 0.04$ & $-0.90 \pm 0.02$ & $1.54$ & $1.80$ & $-0.85$ & $0.9934 \pm 0.0012$ & $0.8805 \pm 0.0138$ & $0.9097$ \\
			$-3$ & $-1$ & $\tfrac{\pi}{4}$ &  & in & $-2.94 \pm 0.01$ & $-0.93 \pm 0.01$ & $-3.00$ & $-1.00$ & $1.24 \pm 0.02$ & $1.15 \pm 0.02$ & $0.78 \pm 0.01$ & $1.24$ & $1.24$ & $0.85$ & $0.9970 \pm 0.0010$ &  &  \\
			$-3$ & $-1$ & $\tfrac{\pi}{4}$ & $0.9$ & out & $-0.95 \pm 0.01$ & $-3.21 \pm 0.07$ & $-0.95$ & $-3.16$ & $0.87 \pm 0.01$ & $15.46 \pm 0.29$ & $0.79 \pm 0.10$ & $0.86$ & $16.24$ & $0.85$ & $0.9993 \pm 0.0004$ & $0.1003 \pm 0.0041$ & $0.0922$ \\
			$-3$ & $-1$ & $\tfrac{\pi}{4}$ & $0.7$ & out & $-1.64 \pm 0.01$ & $-1.96 \pm 0.03$ & $-1.64$ & $-1.83$ & $1.03 \pm 0.02$ & $5.05 \pm 0.09$ & $0.79 \pm 0.04$ & $1.03$ & $5.41$ & $0.85$ & $0.9981 \pm 0.0006$ & $0.3280 \pm 0.0101$ & $0.3177$ \\
			$-3$ & $-1$ & $\tfrac{\pi}{4}$ & $0.5$ & out & $-2.12 \pm 0.01$ & $-1.49 \pm 0.03$ & $-2.12$ & $-1.41$ & $1.20 \pm 0.02$ & $3.02 \pm 0.05$ & $0.79 \pm 0.03$ & $1.20$ & $3.25$ & $0.85$ & $0.9985 \pm 0.0005$ & $0.5905 \pm 0.0130$ & $0.5773$ \\
			$-3$ & $-1$ & $\tfrac{\pi}{4}$ & $0.4$ & out & $-2.32 \pm 0.01$ & $-1.32 \pm 0.03$ & $-2.32$ & $-1.29$ & $1.28 \pm 0.02$ & $2.52 \pm 0.04$ & $0.80 \pm 0.02$ & $1.29$ & $2.71$ & $0.85$ & $0.9989 \pm 0.0004$ & $0.7101 \pm 0.0127$ & $0.6944$ \\
			$-3$ & $-1$ & $\tfrac{\pi}{4}$ & $0.3$ & out & $-2.51 \pm 0.01$ & $-1.23 \pm 0.02$ & $-2.51$ & $-1.20$ & $1.35 \pm 0.02$ & $2.20 \pm 0.04$ & $0.81 \pm 0.02$ & $1.37$ & $2.32$ & $0.85$ & $0.9992 \pm 0.0004$ & $0.8058 \pm 0.0145$ & $0.7914$ \\
			$-3$ & $-1$ & $\tfrac{\pi}{4}$ & $0.2$ & out & $-2.68 \pm 0.01$ & $-1.14 \pm 0.02$ & $-2.68$ & $-1.12$ & $1.44 \pm 0.02$ & $1.94 \pm 0.03$ & $0.81 \pm 0.02$ & $1.46$ & $2.03$ & $0.85$ & $0.9994 \pm 0.0003$ & $0.8737 \pm 0.0104$ & $0.8637$ \\
			$-3$ & $-1$ & $\tfrac{\pi}{4}$ & $0.1$ & out & $-2.83 \pm 0.01$ & $-1.06 \pm 0.02$ & $-2.85$ & $-1.05$ & $1.54 \pm 0.02$ & $1.70 \pm 0.03$ & $0.78 \pm 0.02$ & $1.54$ & $1.80$ & $0.85$ & $0.9991 \pm 0.0004$ & $0.9183 \pm 0.0088$ & $0.9097$ \\
			$3$ & $-1$ & $-\tfrac{\pi}{4}$ &  & in & $3.10 \pm 0.01$ & $-0.95 \pm 0.02$ & $3.00$ & $-1.00$ & $1.32 \pm 0.02$ & $1.25 \pm 0.02$ & $-0.96 \pm 0.02$ & $1.24$ & $1.24$ & $-0.85$ & $0.9874 \pm 0.0042$ &  &  \\
			$3$ & $-1$ & $-\tfrac{\pi}{4}$ & $0.9$ & out & $0.98 \pm 0.01$ & $-3.58 \pm 0.04$ & $0.95$ & $-3.16$ & $0.92 \pm 0.01$ & $15.42 \pm 0.37$ & $-0.95 \pm 0.09$ & $0.86$ & $16.24$ & $-0.85$ & $0.9957 \pm 0.0011$ & $0.0714 \pm 0.0042$ & $0.0922$ \\
			$3$ & $-1$ & $-\tfrac{\pi}{4}$ & $0.7$ & out & $1.66 \pm 0.02$ & $-2.05 \pm 0.03$ & $1.64$ & $-1.83$ & $1.16 \pm 0.02$ & $5.24 \pm 0.11$ & $-0.89 \pm 0.04$ & $1.03$ & $5.41$ & $-0.85$ & $0.9952 \pm 0.0010$ & $0.2703 \pm 0.0097$ & $0.3177$ \\
			$3$ & $-1$ & $-\tfrac{\pi}{4}$ & $0.5$ & out & $2.17 \pm 0.01$ & $-1.59 \pm 0.02$ & $2.12$ & $-1.41$ & $1.40 \pm 0.02$ & $3.19 \pm 0.06$ & $-0.87 \pm 0.02$ & $1.20$ & $3.25$ & $-0.85$ & $0.9936 \pm 0.0008$ & $0.5150 \pm 0.0149$ & $0.5773$ \\
			$3$ & $-1$ & $-\tfrac{\pi}{4}$ & $0.4$ & out & $2.35 \pm 0.01$ & $-1.45 \pm 0.02$ & $2.32$ & $-1.29$ & $1.48 \pm 0.02$ & $2.68 \pm 0.06$ & $-0.93 \pm 0.02$ & $1.29$ & $2.71$ & $-0.85$ & $0.9947 \pm 0.0008$ & $0.6130 \pm 0.0146$ & $0.6944$ \\
			$3$ & $-1$ & $-\tfrac{\pi}{4}$ & $0.3$ & out & $2.58 \pm 0.01$ & $-1.34 \pm 0.02$ & $2.51$ & $-1.20$ & $1.62 \pm 0.02$ & $2.37 \pm 0.05$ & $-0.92 \pm 0.02$ & $1.37$ & $2.32$ & $-0.85$ & $0.9934 \pm 0.0010$ & $0.7087 \pm 0.0145$ & $0.7914$ \\
			$3$ & $-1$ & $-\tfrac{\pi}{4}$ & $0.2$ & out & $2.70 \pm 0.01$ & $-1.24 \pm 0.02$ & $2.68$ & $-1.12$ & $1.68 \pm 0.03$ & $2.04 \pm 0.04$ & $-0.90 \pm 0.02$ & $1.46$ & $2.03$ & $-0.85$ & $0.9945 \pm 0.0011$ & $0.7927 \pm 0.0153$ & $0.8637$ \\
			$3$ & $-1$ & $-\tfrac{\pi}{4}$ & $0.1$ & out & $2.90 \pm 0.01$ & $-1.17 \pm 0.02$ & $2.85$ & $-1.05$ & $1.80 \pm 0.03$ & $1.86 \pm 0.03$ & $-0.93 \pm 0.02$ & $1.54$ & $1.80$ & $-0.85$ & $0.9943 \pm 0.0011$ & $0.8450 \pm 0.0133$ & $0.9097$ \\
			\bottomrule
		\end{tabular}
	}
\end{table*}

% Create the reference section using BibTeX:
\bibliography{NLFF_bib}

\end{document}